\documentclass[11pt,a4paper]{article}
\usepackage[T1]{fontenc}
\usepackage{lmodern}
\usepackage[margin=23mm,top=21mm,bottom=22mm,headheight=14pt,headsep=14pt]{geometry}
\usepackage{amsmath,amssymb,amsthm,mathtools,booktabs,array,multirow}
\usepackage{enumitem,graphicx,xcolor,microtype}
\usepackage[small,labelfont=bf]{caption}
\usepackage[round,authoryear]{natbib}
\definecolor{ink}{RGB}{18,59,86}
\definecolor{sea}{RGB}{0,93,96}
\definecolor{slate}{RGB}{56,81,94}
\usepackage[colorlinks=true,linkcolor=ink,urlcolor=sea,citecolor=sea,
  pdftitle={Is Instant-Runoff Voting Optimal Against Coalitional Manipulation?},
  pdfauthor={Daniel Karabekyan and Alexander Karpov},
  pdfsubject={Social choice, coalitional manipulation and strategic abstention},
  bookmarksopen=true,bookmarksopenlevel=0,bookmarksnumbered=true]{hyperref}
\makeatletter
\def\ps@research{%
  \def\@oddhead{\footnotesize\color{ink}Coalitional manipulation and strategic abstention\hfil D. Karabekyan and A. Karpov}%
  \let\@evenhead\@oddhead
  \def\@oddfoot{\hfil\small\thepage\hfil}\let\@evenfoot\@oddfoot}
\makeatother
\newtheorem{theorem}{Theorem}
\newtheorem{proposition}[theorem]{Proposition}
\newtheorem{lemma}[theorem]{Lemma}
\newtheorem{corollary}[theorem]{Corollary}
\theoremstyle{definition}
\newtheorem{definition}[theorem]{Definition}
\newcommand{\bl}[1]{\par\medskip\noindent#1\par\smallskip}
\newcommand{\sub}[1]{\subsubsection*{#1}}
\newcommand{\partref}[1]{\ref{app:#1}}
\newcommand{\appref}[1]{Appendix~\partref{#1}}
\setlist{leftmargin=*,itemsep=3pt,topsep=4pt}
\title{\vspace{-1.2em}\LARGE\bfseries\color{ink}Is Instant-Runoff Voting Optimal\\[2pt] Against Coalitional Manipulation?}
\author{Daniel Karabekyan\qquad Alexander Karpov\\[4pt]
\normalsize HSE University, Moscow, Russia\\[2pt]
\small\href{mailto:dkarabekyan@hse.ru}{\texttt{dkarabekyan@hse.ru}}\qquad
\href{mailto:akarpov@hse.ru}{\texttt{akarpov@hse.ru}}}
\date{\small 31 December 2026\vspace{-.5em}}

\newcommand{\R}{\mathbb{R}}

\newcommand{\N}{\mathbb{N}}

\newcommand{\pr}{\Pr}
\newcommand{\dd}{\mathrm{d}}
\newcommand{\med}{\operatorname{med}}

\newcommand{\IRV}{\mathrm{IRV}}

\newcommand{\ind}{\mathbf{1}}

\begin{document}
\maketitle
\begin{abstract}
Does instant-runoff voting (IRV) minimize the limiting probability of coalitional manipulation under Impartial Culture? We answer a question of de Panafieu, Durand and Perarnau in the negative for every fixed number of candidates $m\ge3$. Our rules are anonymous Condorcet extensions, neutral away from ties. With three candidates, a single winner-monotone rule beats IRV at every coalition budget for all sufficiently large electorates under fixed priority. It also admits profitable abstention more often at every budget. At a budget of $\lfloor 0.2\sqrt n\rfloor$ voters, limiting reporting risk falls by $1.30$ percentage points and abstention risk rises by $0.29$ points. For this rule, whenever $s$ voters can obtain a preferred winner by abstaining, at most $\lceil s/2\rceil$ of them can elect that winner by changing their reports. This finite bound is sharp. For $m\ge4$ a different rule has lower reporting risk than IRV whenever the budget divided by $\sqrt n$ diverges.
\end{abstract}


\section{Introduction}\label{sec:intro}
How often can a group of voters change the outcome of an election to one that every member prefers? Under Impartial Culture (IC), voters draw their rankings independently and uniformly. For many familiar rules, including all positional scoring rules except veto, the probability that such a group exists tends to one as the electorate grows \citep{KimRoush1996}. Instant-runoff voting (IRV) is an exception. With three candidates, IRV is plurality with runoff \citep{LepelleyValognes1999}. Its limiting probability of manipulation is
\begin{equation}
 r_I(3)=\frac{3}{4\pi}\arccos\!\left(\frac{1}{3}\right)-\frac18
 \approx 0.1688699140.
 \label{eq:irv3-limit}
\end{equation}
The explanation extends to any fixed number of candidates. A \emph{Super Condorcet Winner} (SCW) receives strictly more than $n/|S|$ first places on every restriction to a set $S$ of at least two candidates containing that winner \citep{Durand2025}. Such a candidate survives every round of IRV. A voter who prefers a rival to the winner cannot remove a first place from the winner while both remain in contention. The winner therefore survives every willing coalition as well.

\citet{DePanafieuDurandPerarnau2026} prove that the absence of an SCW is asymptotically sufficient for manipulation. They ask in their Section~6 whether IRV achieves the smallest possible limiting probability among anonymous, neutral rules defined on a proportion of profiles tending to one. Our answer is negative for each fixed $m\ge3$. We give two explicit rules. Both elect a Condorcet winner whenever one exists.

\paragraph{Why the size of the coalition matters.}
For three candidates the unrestricted probabilities for IRV and our rule $F_{69}$ differ by only $0.00348$ percentage points. The comparison changes appreciably when the number of voters who can coordinate is limited. Consider an electorate of size $n$ and a cap of $B$ voters. At $B/\sqrt n\to0.2$ the limiting risk falls from $10.86\%$ to $9.56\%$. At smaller scales, $B=o(\sqrt n)$, the relative reduction approaches $22.6\%$. A single rule achieves the improvement simultaneously for every cap once $n$ is sufficiently large (Theorem~\ref{thm:uniform-dom}). This ordering can reverse in small electorates.

\begin{figure}[htbp]
\centering
\includegraphics[width=.96\linewidth]{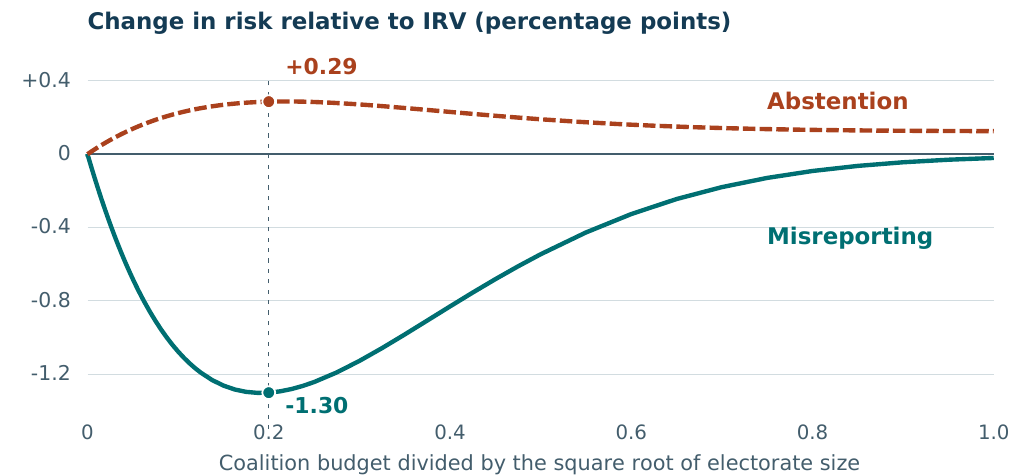}
\caption{Change in the limiting probability that a willing coalition succeeds when $F_{69}$ replaces IRV, in percentage points. A negative value means lower risk under $F_{69}$. Lines join deterministic evaluations. The bounds in Appendices~\partref{C} and~\partref{E} establish the signs between evaluations and beyond the plotted range.}\label{fig:gain}
\end{figure}

\paragraph{A second way to act.}
Voters can also stay home. The possibility of a better outcome through abstention can discourage participation \citep{Mohsin2024}. Figure~\ref{fig:gain} shows the trade-off for the same rules, electorate model and budget. The rule that is harder to manipulate through reports is more susceptible to abstention (Theorem~\ref{thm:abstain}). The two events overlap in a precise way. For a family containing $F_{69}$, a successful withdrawal by $s$ voters implies that at most $\lceil s/2\rceil$ members of the group can obtain the same winner through reports. The bound is sharp, holds in finite elections and fails for IRV (Theorem~\ref{thm:half}).

\paragraph{What the rules change.}
With three candidates the choice left to a Condorcet extension on generic profiles is how to resolve a majority cycle. Our rule evaluates each victory using first places for the victor and last places for the defeated candidate. The pairwise margin determines how these two counts are weighted. We prove that raising the winner on any ballot preserves the outcome.

With four or more candidates we change one part of the SCW test. A candidate below the first-place quota on four names can still be protected if enough of the candidate's first-place ballots would transfer away from particular opponents. Counting the first two positions reveals this possibility. The resulting rule $W$ strictly improves on IRV whenever $B/\sqrt n\to\infty$ (Theorem~\ref{thm:W-all-m}). At four candidates the limiting probability falls from $34.7333\%$ to $34.4233\%$. The construction can violate winner monotonicity. The comparison at finite positive values of $B/\sqrt n$ remains open for these larger fields.

\paragraph{Related work.}
The impossibility results of \citet{Gibbard1973} and \citet{Satterthwaite1975} motivate quantitative comparisons. Minimum coalition sizes have been studied for scoring rules and runoffs \citep{Slinko2002Runoff,Slinko2004,PritchardWilson2007,PritchardWilson2009}. The scale $\sqrt n$ is central to generalized scoring rules, voter influence and limiting manipulation probabilities \citep{XiaConitzer2008,MosselProcacciaRacz2013,Xia2023}. For other comparisons of strategic resistance see \citet{GreenArmytage2014} and \citet{Durand2026}. Under IC, \citet{MajoIRude2026} obtains the same asymptotic SCW criterion for several variants, including Condorcet-IRV, Benham and Smith-IRV. Our rules change which profiles are immune. We also compare the distributions of the minimum number of willing changers.

Participation implies positive involvement, which protects a winner when an additional ballot ranks that winner first \citep{Moulin1988,Perez2001}. IRV satisfies positive involvement, since adding a winner-first ballot preserves every elimination. For Condorcet extensions the same axiom severely restricts the possible winners \citep{BrandtDongPeters2025,Holliday2026}. Its compatibility with additional axioms can depend on the number of candidates \citep{HollidayIncompat,Holliday2026}. We show that Condorcet consistency and positive involvement alone force limiting unrestricted reporting risk one. Earlier work on abstention includes scoring runoffs \citep{LepelleyMerlin2001}, minimal examples \citep{Brandt2022Minimal}, verification \citep{Mohsin2024} and one-dimensional preferences \citep{Mohsin2026}.

\paragraph{Results at a glance.}
The comparisons below hold under IC for fixed $m$ and fixed priority. Section~\ref{sec:model} distinguishes this convention from exact neutrality on a domain of probability tending to one.
\begin{center}
\small
\begin{tabular}{@{}llp{.31\linewidth}p{.355\linewidth}@{}}
\toprule
$m$ & Rule & Lower reporting risk than IRV & Other properties\\
\midrule
$3$ & $F_{69}$ & Every budget for all large $n$ & Winner-monotone. Higher abstention risk at every budget.\\[3pt]
$\ge4$ & $W$ & Whenever $B/\sqrt n\to\infty$ & Can violate winner monotonicity. Finite positive scales remain open.\\
\bottomrule
\end{tabular}
\end{center}
Section~\ref{sec:pi} explains why positive involvement precludes this improvement for Condorcet extensions. Sections~\ref{sec:rule}--\ref{sec:larger} prove the reporting comparisons. Section~\ref{sec:abstention} compares abstention risks and shows how a withdrawing coalition can achieve the same outcome by changing reports.

\section{Model and preliminaries}
\label{sec:model}

A profile $\mathcal P$ consists of $n$ strict rankings on a set $A$ of $m\ge3$ candidates. Its histogram has counts $N_\pi$. A resolute rule $f$ returns one name. Fix a common priority order for ties across all electorate sizes. A willing coalition can change the winner $a$ to $b$ by replacing ballots if each changer sincerely prefers $b$ to $a$. Reports may differ. Let $K_n(f,\mathcal P)$ be the minimum number of changers over all such targets, with minimum $\infty$ if none exist. At integer budget $1\le B\le n$ the IC risk is
\[
  \rho_f(n,B)=\pr(K_n(f,\mathcal P)\le B).
\]
The probability is over the sincere profile. The coalition and its target may depend on that profile. For example, $B=2$ counts an election once if one voter can succeed or if two voters can succeed together, regardless of how many coalitions work. We call $B=n$ the unrestricted budget. Our comparisons hold for each fixed number of candidates as $n$ grows.

\paragraph{Margins and axioms.}
Full margins $D(i,j)$ count votes for $i$ over $j$ minus votes for $j$ over $i$, with $D(i,i)=0$. Set $P_{ij}=D(i,j)/2$, $d(i)=\max_j D(j,i)$ and $R_0=\max_{ij}|D(i,j)|$. Candidate $x$ is \emph{defensible} if $D(y,x)\le d(y)$ for every $y$.

A Condorcet extension elects a strict pairwise winner (CW) whenever present. PI preserves a winner when a voter placing it first joins. Winner monotonicity preserves it under raises that keep all other relative orders fixed. IRV successively drops a candidate with the fewest current first places, breaking elimination ties against the lowest priority.

\paragraph{Priority and neutrality.}
Our rules depend only on the histogram. For each rule let $D_n^*$ exclude all ties in its decision tests on all relevant restrictions. For the piecewise-linear rules used in the comparisons, we remove equality boundaries of the linear tests, omitting identities. These boundaries lie on finitely many nontrivial hyperplanes. Thus $D_n^*$ is invariant with IC probability $1-O(n^{-1/2})$, and the rule is neutral there. We distinguish priority on all profiles from requiring both profiles to lie in $D_n^*$ \citep{KimRoush1996}.

\section{Positive involvement and defensibility}\label{sec:pi}

Suppose we wish to retain IRV's positive involvement (PI) while imposing Condorcet consistency. These requirements restrict the possible winners so tightly that a coalition can typically force any rival to win. The starting point is the defensible-set lemma \citep{Moulin1988,Perez1995,Holliday2024}, stated for strict rankings by \citet[Lemma~8]{Holliday2026}. \emph{Every deterministic Condorcet extension satisfying PI on the full domain elects a defensible candidate.} Indeed, if $D(y, x) > d(y)$, then either $y$ is already a strict CW or $D(y, x) \ge d(y) + 2$ by parity. In the latter case, adding $d(y)+1$ voters ranking $x$ first and $y$ second makes $y$ the strict CW, whereas PI would preserve $x$ at every step.

\begin{theorem}[All-target reachability under defensibility]
\label{thm:defensible-all-m}
Fix $m \ge 3$, a strict-ranking profile with histogram $N$, and distinct candidates $a, b $. If every ranking occurs at least $R_0 + 2$ times, then $b$ can be made the \emph{unique} defensible candidate by a willing coalition of at most $(m-1)R_0 + m$ voters preferring $b$ to $a$, with each changer making a single adjacent swap.
\end{theorem}

\begin{proof}
Set $p = D(a, b)$.
\emph{Stage 1.} For each $x \in A \setminus \{a, b\}$, raise $D(b, x)$ strictly above $\max(0, p)$ in the minimum number of steps of $2$ by replacing ballots of the form $x b a \cdots$ with $b x a \cdots$ (fixing any common order on the remaining candidates). Each such replacement changes only the pair $(b, x)$, uses a distinct willing source type, and requires at most $R_0 + 1$ voters (within supply). Afterward, $D(b, x) > \max(0, p) = d(b)$ for every $x \neq a, b$, so every $x \neq a, b$ is indefensible because of $b$. If $p < 0$, then $b$ is now the strict CW and we stop.

\emph{Stage 2.} If $p \ge 0$, pick any $c \in A \setminus \{a, b\}$. After Stage 1, $H \coloneqq \max_{z \neq a} D(z, c) \le R_0 + 2$ because each Stage-1 margin was either unchanged or stopped at the first value above $\max(0, p)$. Replace ballots of the form $b a c \cdots$ with $b c a \cdots$ until $D(c, a) > H$. This uses at most $R_0 + 2$ further willing voters of a fresh type and alters only $(c, a)$. Now $d(c) = H < D(c, a)$, so $a$ is indefensible because of $c$. Meanwhile $b$'s only possible defeat is $D(a, b) = p < D(b, c) \le H < D(c, a) \le d(a)$, so $b$ is defensible. The total number of changers is at most $(m-2)(R_0 + 1) + (R_0 + 2) = (m-1)R_0 + m$.
\end{proof}

Under IC, $R_0=O_{\pr}(\sqrt n)$ and every ranking count is $\Omega_{\pr}(n)$. Hence if $B_n/\sqrt n\to\infty$, every rival is separately attainable with probability tending to one. This holds for every Condorcet extension with PI.

\section{Adaptive pairwise scores}
\label{sec:rule}

On a majority cycle, which victories should count? We combine the first-place support of the victor with the last-place opposition to the loser. The margin determines the weight. For $m=3$ use $F_i = f_i - n/3$ (centered first places of $i$), $L_j = \ell_j - n/3$ (centered last places of $j$), and $P_{ij} = \#(i > j) - n/2$ (pairwise half-margin of $i$ over $j$). Let $h \colon \R \to \R$ be any nondecreasing $1$-Lipschitz function with $h(0) = 0$. For an ordered pair $(i, j)$ with third candidate $k$, define the \emph{pairwise comparison score}
\begin{equation}
  S_{ij} = F_i + h(P_{ij} - F_i) - h(P_{ij} - L_j).
  \label{eq:score-general}
\end{equation}
Our primary parametric family is the \emph{two-slope} family
\begin{equation}
  h_{\mu, e}(v) = \mu \min(v, 0) + e \max(v, 0), \qquad \mu, e \in [0, 1].
  \label{eq:two-slope}
\end{equation}
Write $F_{\mu,e}$ for the rule associated with these slopes. For our main example $F_{69}$ choose $\mu=27/69=9/23$, $e=1/69$. These rational slopes approximate a pair found by numerical search (\appref{B}). We verify their performance directly. Writing $u_+=\max(u,0)$, the following formula becomes integral after multiplication by six.
\begin{equation}
  69\, S_{ij} = 68 F_i + L_j + 26\bigl[(L_j - P_{ij})_+ - (F_i - P_{ij})_+\bigr].
  \label{eq:f69}
\end{equation}
At $\mu=e=0$ we obtain the baseline $F_0$ with $S_{ij}=F_i$.

\begin{definition}[The adaptive pairwise rule $F_h$]
\label{def:rule}
On three candidates proceed as follows.
\begin{enumerate}[label=(\arabic*),nosep]
  \item If at least one candidate has no strict pairwise defeat, elect the candidate with the most first-place votes among all undefeated candidates (breaking exact ties by fixed priority).
  \item Otherwise there is a strict majority cycle. Mark a strict majority victory $i \to j$ if $S_{ij} > 0$, or if $S_{ij} = 0$ and $i$ precedes $j$ in the fixed priority order. Elect the unique candidate that sends a marked victory and receives none (\emph{the unique marked source}).
\end{enumerate}
\end{definition}

\paragraph{Example.}
Take nine voters with counts $(1,2,0,4,2,0)$ in the order $abc,acb,bac,bca,cab,cba$. The cycle victories $ab,bc,ca$ have support $5,5,6$. First counts are $(3,4,2)$. Although $F_a=0$, four voters rank $b$ last, so $L_b=1$ and $69S_{ab}=1+26(1-1/2)=14$. The cycle scores are $(14,53,-67)/69$. Marking $ab$ and $bc$ elects $a$. One $bca$ voter can elect $c$ by reporting $cba$.

\paragraph{Well-definedness and cyclic balance.}
Let $X_{ijk} = N_{ijk} - n/6$ be the centered count of ranking $ijk$. Direct counting gives the identities $P_{ij} - L_j = X_{ijk}$ and $P_{ij} - F_i = X_{kij}$. Writing $J(v) = v - h(v)$ (also nondecreasing and $1$-Lipschitz), \eqref{eq:score-general} rewrites as
\begin{equation}
  S_{ij} = J(X_{ijk}) + X_{ikj} + h(X_{kij}),
  \label{eq:three-cells}
\end{equation}
a sum over the rankings supporting $i$ over $j$. For each rotation $(i,j,k)$ of a strict cycle $a>b>c>a$, put
\[
 V_i=f_i-f_k+3h(X_{kij}).
\]
Then $V_i-V_j=3S_{ij}$. Hence the scores around the cycle sum to zero and the marked source is the highest $V_i$ with priority. Thus $F_h$ is well-defined on every profile, anonymous, homogeneous under replication (for homogeneous $h$, such as $h_{\mu,e}$), neutral away from priority ties, Condorcet-consistent, and Pareto-efficient (a Pareto-dominated candidate cannot belong to a strict $3$-cycle and is defeated).

At zero slopes $V_i=f_i-f_k$ is the first-place lead over the candidate who beats $i$. This is the three-candidate cycle score \emph{fpA-fpC}, attributed by \citet{Venzke2024} to Kristofer Munsterhjelm. Only candidates above $n/3$ send marks when no one is exactly at quota. A sole qualifier wins, and with two qualifiers their pairwise winner wins. Away from quota and pairwise ties this gives Condorcet followed by Carey's rule \citep{McCabeSlinko2006}.

For equal slopes $t$, a majority victory is marked when $(1-t)F_i+tL_j>0$, with priority at equality. Black's rule would require a different comparison. Subtracting the reverse score gives
\[
 S_{ij}-S_{ji}=(1-t)(f_i-f_j)-t(\ell_i-\ell_j),
\]
the difference of positional scores with weights $(1,t,0)$. At $t=1/2$ the \emph{difference} gives Borda on cycles. The rule itself still uses the sign of the forward score. For example, $(5,3,3,7,5,0)$ gives the cycle $a>b>c>a$. Our equal-slope rule at $t=1/2$ elects $a$ by $S_{ab}>0>S_{ca}$, whereas Black's rule elects $b$ by Borda scores $(24,25,20)$.

\paragraph{Adaptive weight interpretation.}
For $F_i \neq L_j$, write $S_{ij} = (1 - \theta_{ij}) F_i + \theta_{ij} L_j$. Under $h_{\mu, e}$,
\begin{equation}
  \theta_{ij} = e + (\mu - e) \left[\frac{\max(F_i, L_j) - P_{ij}}{|F_i - L_j|}\right]_0^1,
  \label{eq:secant-weight}
\end{equation}
where $[u]_0^1 = \min(1, \max(0, u))$. The weight is the secant slope of $h$ between $P_{ij}-L_j$ and $P_{ij}-F_i$. It is $e$ when $P_{ij}$ lies above both totals and $\mu$ when it lies below both. If $F_i=L_j$, their common value is the score.

\paragraph{Why two slopes?}
Consider $S=P-T(x,z)$ with $x=P-L,\ z=P-F$ and a common rationally homogeneous threshold between its arguments. If every strict cycle admits the marked-source decision and $T(1,0),T(0,1)>0$, its marks agree with a unique two-slope pair on strict victories. Three positive thresholds must sum to the total cycle margin. Otherwise all three edges could simultaneously be marked or all unmarked. \appref{A} derives the resulting representation.
\subsection{Winner monotonicity}

\begin{theorem}
\label{thm:monotone}

  For every nondecreasing $1$-Lipschitz function $h \colon \R \to \R$ with $h(0) = 0$, the voting rule $F_h$ satisfies \emph{winner monotonicity}.

\end{theorem}

\begin{proof}
Decompose any raise of the winner $a$ into adjacent raises. If $a$ starts undefeated, $a$ stays undefeated, its first-place count cannot decrease, and no rival can become newly undefeated (since pairwise margins not involving $a$ are unchanged and $a$'s margins only improve). Now suppose $a$ wins a strict cycle $a > b > c > a$. Using ballot order $1=abc$, $2=acb$, $3=bac$, $4=bca$, $5=cab$, $6=cba$ and $x_i = N_i - n/6$, the outgoing score $f = S_{ab} = J(x_1) + x_2 + h(x_5)$ passes and the incoming score $k = S_{ca} = J(x_5) + x_6 + h(x_4)$ fails. Because $h$ and $J = \mathrm{id} - h$ are nondecreasing and $1$-Lipschitz, every unit increment of either lies in $[0, 1]$. The table lists the four possible adjacent raises of $a$. Each $\Delta$ denotes the nonnegative increment across the unit interval traversed by the indicated cell.
\begin{center}
\small
\begin{tabular}{@{}lll@{}}
\toprule
Raise & Outgoing $f$ & Incoming $k$ \\
\midrule
$3 \to 1$ ($bac \to abc$) & $+\Delta J(x_1) \ge 0$ & $0$ \\
$4 \to 3$ ($bca \to bac$) & $0$ & $-\Delta h(x_4) \le 0$ \\
$6 \to 5$ ($cba \to cab$) & $+\Delta h(x_5) \ge 0$ & $+\Delta J(x_5) - 1 \le 0$ \\
$5 \to 2$ ($cab \to acb$) & $+1 - \Delta h(x_5) \ge 0$ & $-\Delta J(x_5) \le 0$ \\
\bottomrule
\end{tabular}
\end{center}
Thus $f$ weakly increases and $k$ weakly decreases, so both mark decisions persist (including at exact zeros). If the raise breaks the cycle, $a > b > c$ persists, so $a$ becomes the unique undefeated candidate and still wins.

\end{proof}

The specific rule $F_{69}$ fails PI. Return to the nine-voter example. Adding one $acb$ voter leaves only $c$ undefeated under $F_{69}$.
\section{Minimum coalition size}
\label{sec:algo}

In the ballot order of the example put $x_i=N_i-n/6$ and $F_a=x_1+x_2,\ F_b=x_3+x_4,\ F_c=x_5+x_6$.
The coalition can recruit only voters who prefer the target. Counting the ballots it cannot take away gives the exact cost. Fix a winner change $a \to b$, with $P = F_a + x_5$, $Q = F_a + x_3$, $M = F_b + x_1$ denoting the half-margins of $a > b$, $a > c$, and $b > c$. Let $f, g, k$ denote the scores $S_{ab}, S_{bc}, S_{ca}$ from~\eqref{eq:three-cells} (even when a pair is tied or reversed). Say an edge score \emph{passes} if it is strictly positive, or zero with priority for its source.

\begin{lemma}[Reachability]
\label{lem:reach}
A final histogram $N'$ of the same size $n$ is attainable by a willing coalition preferring $b$ to $a$ if and only if the three protected cells $\{1, 2, 5\}$ (rankings $abc, acb, cab$, which rank $a$ above $b$) satisfy $N'_i \ge N_i$ for $i \in \{1, 2, 5\}$. When attainable, the minimum number of changers is $\sum_{i=1}^6 (N_i - N'_i)_+$. Consequently, neither $P$ nor $f$ can decrease under any willing coalition for $b$.
\end{lemma}

\begin{proof}
Willing voters belong exclusively to cells $\{3, 4, 6\}$, so cells $\{1, 2, 5\}$ cannot lose voters. Conversely, if $N'_i \ge N_i$ for $i \in \{1, 2, 5\}$, matching every deficit $(N_i - N'_i)_+$ in $\{3, 4, 6\}$ arbitrarily to surpluses $(N'_j - N_j)_+$ realizes $N'$ using $\sum_i (N_i - N'_i)_+$ willing changers. Since $P = x_1 + x_2 + x_5$ and $f = J(x_1) + x_2 + h(x_5)$ are nondecreasing in $(x_1, x_2, x_5)$, neither can decrease.
\end{proof}

For an undefeated winner, examine each challenger separately. In a cycle only the candidate who beats the winner can succeed. The next result gives the least cost for each attainable target.

\begin{theorem}[Exact minimum manipulating coalition size]
\label{thm:exact-cost}
Let $h$ be nondecreasing and $1$-Lipschitz with $h(0) = 0$, and let $a = F_h(\mathcal P)$.
\begin{enumerate}[label=(\alph*)]
  \item \textbf{Undefeated winner, strict defeat of target ($P > 0$, $Q \ge 0$).} If $f$ passes, the cost to elect $b$ is $\infty$. Otherwise, let $q = \lfloor Q \rfloor + 1$ and $r = \max(0, \lfloor -M \rfloor + 1)$. If $q > N_3$ or $r > N_6$, the cost is $\infty$. Otherwise, the exact minimum cost is the smallest integer $s \in [q + r,\, q + N_6]$ such that
  \[
    g_s \coloneqq g + s - q - h(x_4 + s) + h(x_4)
  \]
  passes for $b \to c$ (or $\infty$ if none exists), realized by moving $q$ voters $3 \to 4$ and $s - q$ voters $6 \to 4$. Because $s \mapsto g_s$ is nondecreasing, $s$ is found in $O(\log n)$ evaluations via binary search.

  \item \textbf{Pair tie ($P=0$, $Q\ge0$).} If an attack exists, some optimum preserves the tie. Set $y=\Delta N_3,\ z=\Delta N_6$. Splitting by the signs of $Q+y$ and $M-z$ reduces a cap test to integer intervals for $y,z,y+z$ (\appref{B}). Binary search takes $O(\log n)$ operations.

  \item \textbf{Strict majority cycle ($P, M > 0 > Q$).} The marked edge $a \to b$ permanently bars $b$, so only challenger $c$ is attainable, at cost at most $d = \lceil M \rceil$ (via $d$ moves $4 \to 6$, since $M = N_4 + Q - N_2 < N_4$). The exact minimum cost is the lesser of $d$ and the minimum $u + v < d$ over integers $u, v \ge 0$ with $v \le N_5$ and $v < P$ such that
  \[
    k + G_4(u) + K_5(v) \text{ passes} \qquad \text{and} \qquad g - G_4(u) \text{ fails},
  \]
  where $G_4(u) = u + h(x_4 - u) - h(x_4)$ and $K_5(v) = h(x_5) - h(x_5 - v)$, realized by moving $u$ voters $4 \to 6$ and $v$ voters $5 \to 6$. If every secant slope of $h$ is at most $1/2$, as for $F_{69}$ and $F_0$, it suffices to take $v=0$. Binary search for the first $s<d$ at which $k+G_4(s)$ passes, returning $d$ if none exists. This takes $O(\log n)$ operations. \appref{B} gives algorithms for the other slopes.
\end{enumerate}
\end{theorem}

\begin{proof}
\emph{Part~(a).} If $f$ passes, Lemma~\ref{lem:reach} preserves $P' > 0$ and $f'$ passing, barring $b$. Otherwise $b$ needs a strict cycle $a > b > c > a$ with $Q' < 0$ and $M' > 0$, requiring at least $q$ removals of type $3$ and $r$ removals of type $6$. For any attack of size $s$, write $d_i = N'_i - N_i \ge 0$ ($i \in \{1,2,5\}$) and $w = N'_4 - N_4 \le s$. The conditions $Q' < 0$ and $N'_6 \ge 0$ yield $x'_3 \le x_3 - d_1 - d_2 - \max(q, w - N_6)$. Since $h(x'_1) - h(x_1) \le d_1$,
\[
  g' - g \le J(x_4 + w) - J(x_4) - \max(q, w - N_6).
\]
The right-hand side is weakly increasing in $w$ up to $q + N_6$ and weakly decreasing thereafter, and is attained at every $w = s \in [q+r, q+N_6]$ by moving $q$ voters $3 \to 4$ and $s - q$ voters $6 \to 4$.

\emph{Part~(b).} Any attack achieving $P' > 0$ must yield $Q' < 0$ and $M' > 0$; redirecting all net additions in protected cells $\{1,2,5\}$ to type $4$ weakly reduces $Q'$, weakly increases $M'$, restores $P' = 0$, and makes $b$ uniquely undefeated at no extra cost. With protected cells fixed, conservation gives $\Delta N_4 = -y - z$ and cost $\max(|y|,|z|,|y+z|)$, and two integer intervals sum to an integer interval.

\emph{Part~(c).} Each $4\to6$ reduces $M$ by one and leaves $P,Q$ fixed. After $d$ such moves $c$ is uniquely undefeated. At cost $< d$, $b$ still beats $c$ ($M' > 0$), so $c$ requires $Q' < 0$ and $P' > 0$ (else $a$ or $b$ is undefeated), with $c \to a$ passing and $b \to c$ failing. Given any willing attack (using cells $\{4,5,6\}$), redirecting net additions in $\{1,2\}$ to $5$, additions in $3$ to $6$, and any surpluses in $4$, then $5$, to $6$ weakly increases $k'$, weakly decreases $g'$, preserves $P' > 0$, and never increases total cost. Indeed, the final counts in cells 4 and 5 are the smaller of the original and redirected counts. Cell 6 absorbs the balance. The score changes follow from monotonicity of $J,h$ and their unit Lipschitz bounds. Thus moves $4 \to 6$ ($u$ voters) and $5 \to 6$ ($v$ voters) suffice. If all slopes of $h$ are $\le 1/2$, then $G_4(u+v) - G_4(u) \ge v/2 \ge K_5(v)$, so setting $v = 0$ weakly improves both inequalities; with $v=0$, $f$ stays unchanged and passing, so $k'$ passing forces $g'$ to fail by $f'+g'+k'=0$ and transitivity of priority at a triple zero.
\end{proof}

\section{Comparison across coalition budgets}
\label{sec:asymptotics}

Table~\ref{tab:f69-vs-irv} compares the distributions of minimum coalition size. Theorem~\ref{thm:uniform-dom} establishes the sign of the gain for every budget.

\subsection{Limiting cost distribution}

\emph{IRV benchmark.} Order the six rankings as $abc, acb, bac, bca, cab, cba$ with Gaussian limits $X_1, \dots, X_6$ of $(N_i - n/6)/\sqrt{n}$ having covariance $(I - \ind\ind^\top/6)/6$, and set $F_a = X_1 + X_2$, $F_b = X_3 + X_4$, $F_c = X_5 + X_6$, $P = F_a + X_5$, $Q = F_a + X_3$. When IRV eliminates $c$ and elects $a$ ($F_c < \min(F_a,F_b)$ and $P > 0$), the limiting cost is
\begin{equation}
  K_I = \begin{cases}
    F_a - F_c & \text{if } F_a < 0,\\
    (F_b - F_c)/2 & \text{if } F_a > 0,\ Q < 0,\\
    \infty & \text{if } F_a > 0,\ Q > 0,
  \end{cases}
  \label{eq:irv-cost}
\end{equation}
Indeed, the winner cannot lose the same final against willing voters. To eliminate $a$ requires lifting both rivals to $F_a$, possible first at $F_a-F_c$ when $F_a<0$. To eliminate $b$ requires closing $F_b-F_c$ at speed at most two, profitable for $c$ when $Q<0$. For $F_a<0$ one has $F_a-F_c<(F_b-F_c)/2$. Both costs are attained up to slack by switching $bca \to cba$.

Write $R(t)=\pr(K_I\le t)$ for finite $t$, with $R(\infty)=\pr(K_I<\infty)=r_I(3)$. Set $M=F_b+X_1$ and use the corresponding scaled scores.

For $\mu,e\in[0,1/2]$ set $V=(\mathrm{id}-h_{\mu,e})^{-1}$. Theorem~\ref{thm:exact-cost} gives the following scaled costs.
\begin{itemize}[nosep]
  \item \emph{Transitive majority} ($P,Q,M>0$). Minimize over the applicable terms ($\min\varnothing=\infty$).

\begin{gather*}
    \max\bigl\{Q,\, V(F_a - h(X_1)) - X_4\bigr\} \text{ if } S_{ab} < 0, \\
    \max\bigl\{P + M,\, V(F_a - h(X_2)) - X_6\bigr\} \text{ if } S_{ac} < 0.
\end{gather*}
  \item \emph{Cyclic majority ($P, M > 0 > Q$ with $f > 0 > k$):}
  \[
    \min\bigl\{M,\, X_4 - V(-Q - h(X_5))\bigr\}.
  \]
\end{itemize}
In the cyclic term $k=S_{ca}$ and $f=S_{ab}$. Let $U_h(t)$ denote the resulting limiting CDF for $B_n/\sqrt{n} \to t \in (0, \infty)$. For $\mu \in [0,1]$ and $0\le e < 1$, $g_s$ in Theorem~\ref{thm:exact-cost}(a) eventually grows at rate $1-e>0$. Thus a missing outgoing mark at a CW allows an attack with $O(\sqrt n)$ changes on compact sets of scaled counts. Part~(c) gives the same bound on cycles. Hence the limiting \emph{unrestricted immunity probability} is
\begin{equation}
  1 - U_h(\infty) = 3\,\pr\bigl(P > 0,\ Q > 0,\ S_{ab} > 0,\ S_{ac} > 0\bigr).
  \label{eq:unrestricted-immunity}
\end{equation}
For $F_0$ both scores equal $F_a$, recovering the SCW probability. Indeed $(F_a,P,Q)$ has correlations $1/\sqrt2,1/\sqrt2,1/3$. The trivariate orthant formula gives the immunity probability
$3[1/8+(\pi/2+\arcsin(1/3))/(4\pi)]$, whose complement is~\eqref{eq:irv3-limit}. For $F_{69}$ protection changes in both directions. On $(-1,-1,112,-110,112,-112)$ the CW $a$ has $F_a=-2$ but both scores equal $1/69$. On $(100,-99,2,10,0,-13)$ we have $F_a=1$, $P=1$, $Q=3$, yet $69S_{ab}=-31$.

\subsection{Uniform dominance}

\begin{theorem}[Reporting risk, computer-assisted]
\label{thm:uniform-dom}
For $F_{69}$ under IC with three names and fixed priority, there exists $n_0 \in \N$ such that for every $n \ge n_0$ and every integer coalition budget $1 \le B \le n$,
\[
  \rho_{69}(n, B) < \rho_{\IRV}(n, B).
\]
More precisely, with $w(t)=\min(60t,1)$,
\[
 \liminf_{n\to\infty}\min_{1\le B\le n}
 \frac{\rho_{\IRV}(n,B)-\rho_{69}(n,B)}{w(B/\sqrt n)}
 \ge 10^{-6}.
\]
\end{theorem}

\begin{table}[htbp]
\centering
\small
\begin{tabular}{@{}rrrrr@{}}
\toprule
$t$ & IRV & $F_0$ & $F_{69}$ & Gain over IRV ($F_{69}$) \\
\midrule
$0+$ (slope) & $0.75213535$ & $0.55531236$ & $0.58222582$ & $22.59\%$ relative \\
$0.05$ & $0.03486775$ & $0.02709342$ & $0.02805939$ & $0.68084$ \\
$0.10$ & $0.06437335$ & $0.05246569$ & $0.05360576$ & $1.07676$ \\
$0.20$ & $0.10864769$ & $0.09591263$ & $0.09563907$ & $1.30086$ \\
$0.25$ & $0.12438859$ & $0.11326566$ & $0.11195788$ & $1.24307$ \\
$0.50$ & $0.16147923$ & $0.15911788$ & $0.15601891$ & $0.54603$ \\
$1.00$ & $0.16881829$ & $0.16882049$ & $0.16861077$ & $0.02075$ \\
$\infty$ & $0.16886991$ & $0.16886991$ & $0.16883510$ & $0.00348$ \\
\bottomrule
\end{tabular}
\caption{Limiting reporting risk for three candidates under IC at $t=\lim B/\sqrt n$. The last column gives the reduction from IRV to $F_{69}$ in percentage points. The first row gives right derivatives of the limiting curves and the relative reduction. All entries are rounded from deterministic enclosures.}
\label{tab:f69-vs-irv}
\end{table}

\begin{proof}[Proof sketch]
Consider subsequences with $B_n/\sqrt n$ converging in $[0,\infty]$. The cost formulas and lattice counts give the limiting expressions. The computer verifies the inequalities between Gaussian integrals and their slopes with rigorous error bounds (\appref{C}).

\emph{1. Vanishing scaled budgets ($1 \le B_n = o(\sqrt{n})$).}
For $F_{69}$, the $6$ kinks, $24$ score arms, $3$ pairwise walls, and $3$ first-count walls have pairwise distinct normals on the $5$-dimensional zero-sum space. Removing strips within $O(B+1)$ of any two distinct walls simultaneously eliminates mass $O((B+1)^2/n) = o(B/\sqrt{n})$. At an isolated score tie or single pair tie, the rule selects an adjacent region's outcome, and a kink alone cannot switch the outcome. For IRV use the three first-count differences and three pairwise walls. On each directed profitable crossing, the maximizing single replacement is primitive in the integer histogram lattice. Completing it to a unimodular basis shows that on each parallel lattice line exactly $B$ source points cross the half-open strip of width $B$ in step units, attained by repeating the optimal single-voter move. Summing the local CLT over the four transverse coordinates yields $\rho_{69}(n, B_n) = U'_{69}(0+) B_n/\sqrt{n} + o(B_n/\sqrt{n})$ and $\rho_{\IRV}(n, B_n) = R'(0+) B_n/\sqrt{n} + o(B_n/\sqrt{n})$, with certified enclosures $U'_{69}(0+) \in (0.58222581730, 0.58222581731)$ and $R'(0+) \in (0.75213534, 0.75213535)$.

\emph{2. Positive scaled budgets ($B_n/\sqrt{n} \to t \in (0, \infty)$).}
On the zero-sum space the tests partition the vulnerable profiles into $46$ transitive and $35$ cyclic cells for $F_{69}$ and six for IRV, up to relabeling. The Gaussian recursion in Section~\ref{sec:gaussian-integration}, evaluated with outward rounding on 652 intervals using 48 terms (Appendices~\partref{C2}--\partref{C3}), gives $R(t)-U_{69}(t)>10^{-6}w(t)$ on $(0,2]$. For $t>2$, use $R(2)-U_{69}(\infty)>10^{-6}$.

\emph{3. Diverging scaled budgets.}
For $h=h_{9/23,1/69}$ put $\psi(x)=\max\{-F_a,h^{-1}(h(x)-F_a)\}$. The four tests in~\eqref{eq:unrestricted-immunity} become
\[
        X_5>\psi(X_1),\qquad X_3>\psi(X_2).
\]
Splitting the $(X_1,X_2)$ plane into 30 sectors makes these bounds linear. Independent orthant integration \citep{Plackett1954} gives $U_{69}(\infty)=0.16883510352\ldots$ and a gap above $3.48105\cdot10^{-5}$.
\end{proof}

\paragraph{What do the two slopes buy?}
At $t=0.10$ the simpler $F_0$ beats even $F_{69}$. At $t=0.20$ it captures $97.9\%$ of the reduction from IRV to $F_{69}$. But $F_0$ loses narrowly to IRV at $t=1$ and ties it in the unrestricted limit. The advantage of $F_{69}$ is that its improvement over IRV persists across budgets. Throughout $0.15\le t\le0.25$ the gain lies between $1.24$ and $1.31$ percentage points (\appref{C3}). We do not claim optimality of these slopes.

\paragraph{Small electorates.}
At $n=49$ exact IC enumeration gives reporting risks of $7.94\%$ for IRV and $6.55\%$ for $F_{69}$ at $B=1$, but $15.33\%$ and $17.07\%$ at $B=49$, even though pairwise ties are impossible. At $n=B=48$ the risks are $14.91\%$ and $29.10\%$, respectively (\appref{B}).

\begin{corollary}[The IRV optimality question]
\label{cor:refute}
Restricting $F_{69}$ to the invariant domain $D_n^*$ of profiles with no tied pairwise comparison and no tied score $S_{ij} = 0$ yields an anonymous, \emph{exactly neutral} Condorcet-consistent, winner-monotone rule with $\pr_{\mathrm{IC}}(D_n^*) = 1 - O(n^{-1/2})$ whose limiting unrestricted coalitional manipulability under IC is $u\approx16.88351\%$, strictly below $r_I(3)\approx16.88699\%$.
\end{corollary}

\begin{proof}
Removing tie destinations can only shrink the set of vulnerable sources, and every generic vulnerable profile admits a strict attack. Small transfers from one willing type to all other rankings span the zero-sum space. They avoid unused ties while preserving strict slack. Hence the restricted limit equals $u < r_I(3)$.
\end{proof}

\subsection{Gaussian section integration}\label{sec:gaussian-integration}
Whiten the Gaussian on each cost cell and write its cost as $\ell^\top Z$. At cost $t$, the facet inequality $(\alpha\ell+e)^\top Z\ge0$ with $e\perp\ell$ becomes $e^\top Z\ge-\alpha t$. Let $p(t)$ be the conditional cell probability and $p_j(t)$ the corresponding probability on facet $j$. Differentiating the moving boundaries gives
\[
 p'(t)=\sum_j\beta_j\phi(\beta_jt)p_j(t),
 \qquad \beta_j=\alpha_j/\|e_j\|,
\]
with $\phi$ the standard normal density. Only moving facets meeting positive cost levels enter. Each step reduces dimension. At infinity an adverse moving constraint gives zero, otherwise only stationary inequalities remain. The unconditional density contribution is $p(t)\phi(t/\|\ell\|)/\|\ell\|$.

Integrate the face probabilities backwards from $2^{31}$ to zero and the root densities forwards from zero. On $[l,r]$ use $x=(r-t)/(r-l)$. On the complex disk $|x|\le4$ the absolute scaled kernels are below $1/8$. Recursion gives a disk bound $M$ and truncation error at most $2M/4^{48}$. Bound the density difference from below by its constant coefficient plus all negative higher coefficients, less rounding and truncation errors. Its integral gives an affine lower bound on the gap. The kink $1/60$ is a mesh point, so endpoint checks verify the barrier on the full interval. \appref{C} gives details and a second integration.

\section{Four or more candidates}
\label{sec:larger}

Multiple cycles complicate the direct extension of~\eqref{eq:score-general}. For example, take $2,1,5$ copies of $ACBD,ACDB,ADBC$ and both rotations of $A,B,C$. With first and last counts centered at $n/4$, the scores on $AB,BC,CA,AD,BD,CD$ all equal $2-\mu-e$. Thus all four names receive marks unless $\mu=e=1$. We instead modify the SCW test on four names.

\begin{definition}[The first-transfer rule $W_\alpha$ and $W = W_{1/2}$]
\label{def:W}
For $m\ge4$ proceed as follows. For general $\alpha\ge0$ the procedure requires a survivor in step (3). Theorem~\ref{thm:W-all-m} guarantees one for $W$.
\begin{enumerate}[label=(\arabic*),nosep]
  \item Elect a strict CW whenever one exists. While more than four candidates remain and no strict CW exists, eliminate a candidate with the fewest current first-place votes (breaking ties against lowest priority) and repeat.
  \item Once four finalists $Q$ remain, if any candidate has no strict pairwise defeat on $Q$, elect the highest full four-name Borda scorer among undefeated finalists (with priority tie-breaking).
  \item Otherwise, on the restricted ballots let $f_i$ count firsts for $i$ and $x_{ij}$ count ballots beginning with $ij$. Set $F_i = f_i - n/4$, $D^*_{ij} = x_{ij} - n/12$, and
  \begin{equation}
    R_i(\alpha) = F_i + \alpha \med_{j \neq i}(-D^*_{ij})_+,
    \label{eq:Ri}
  \end{equation}
  with $\alpha = 1/2$ for $W$. Draw a directed exclusion $i \to j$ if $i$ strictly beats $j$, $R_i(\alpha) > 0$, and $f_i + x_{ki} > n/3$ for both other finalists $k \in Q \setminus \{i, j\}$. Apply all exclusions simultaneously and elect the highest full four-name Borda scorer with no incoming arrow (breaking ties by priority).
\end{enumerate}
\end{definition}

Here Borda awards $3,2,1,0$ points in descending order. The number $f_i+x_{ki}$ counts first places for $i$ after $k$ leaves the four-name election. The two triple tests retain exactly the SCW conditions needed for $i$ against $j$. The median in~\eqref{eq:Ri} allows $i$ to remain active below quota when two transfer counts in its own row are sufficiently small.

For any nonsingleton subset $S \ni a$, let $f_a(S)$ count first places on the restriction to $S$ and write $T_a(S)=f_a(S)-n/|S|$. The IRV Super Condorcet Winner event is $\{T_a(S) > 0 \text{ for all } S \ni a,\ |S| \ge 2\}$. Replacing only the four-set tests $T_a(S) > 0$ by $R_a(S) > 0$ defines the modified protection event of $W$.

\begin{theorem}[Diverging scaled budgets]
\label{thm:W-all-m}
For each fixed $m\ge4$ the following statements hold.
\begin{enumerate}[label=(\alph*),nosep]
  \item Under $W$ ($\alpha = 1/2$), the exclusion digraph on the four finalists is always acyclic, so a survivor always exists.
  \item The modified protection event guarantees immunity to any willing coalition under $W$ and has strictly greater limiting IC probability than the IRV SCW event. Hence for $B_n/\sqrt{n} \to \infty$,
  \[
    \liminf_{n \to \infty}\bigl(\rho_{\IRV}(n, B_n) - \rho_W(n, B_n)\bigr) > 0.
  \]
  \item Let $\pi_W$ be the limiting probability that a specified name satisfies the modified protection event. If $B_n/\sqrt n\to\infty$, then $\rho_W(n,B_n)\to1-m\pi_W$. At $m=4$ the limits for IRV and $W$ round to $0.34733304$ and $0.34423274$, respectively.
\end{enumerate}
\end{theorem}

\begin{proof}
\emph{(a)} No $2$-cycle can exist because edges require strict majority. A $3$-cycle on $\{1,2,3\}$ with fourth candidate $4$ would require $f_i + x_{4i} > n/3$ for all $i \in \{1,2,3\}$, summing to $f_1 + f_2 + f_3 + f_4 = n$, impossible. In a $4$-cycle, pick any $i$ with $F_i \le 0$. Each $j$ other than $i$ and its predecessor $p(i)$ has a successor after deleting $i$, so $F_j + D^*_{ij} > 0$. Since $R_i(1/2) > 0$, at least two $D^*_{ij}$ lie below $2F_i$, so at least one lies in $Q \setminus \{i, p(i)\}$, giving $F_j > -2F_i \ge 0$. Thus at least two candidates have $F > 0$ (if only one $p$ had $F_p > 0$, applying the argument to the successor of $p$ excludes $p$, contradiction). Choose $i$ minimizing $F_i$. Since the four centered counts sum to zero, $F_i<0$. At most two counts are nonpositive. Thus the total positive excess is at most $-2F_i$, contradicting $F_j>-2F_i$.

\emph{(b)} A voter preferring $b$ to $a$ cannot remove an $a$-first ballot on any restriction containing both. Adding an $a$-first ballot on a four-set raises $F_a$ by $1$ and one $D^*_{aj}$ by $1$, so $F_a$ and every $2F_a - D^*_{aj}$ never decrease, preserving $R_a > 0$ and the arrow $a \to b$. While both names remain, $a$ stays above quota before the last four, and $b$ cannot be undefeated. On the sincere profile $a$ is a strict CW. Every SCW passes the modified tests since $R_a\ge F_a$. By \appref{D1}, IRV has limiting risk equal to the probability of no SCW throughout this budget regime.

To see that the gain is strict, group signed ballot masses by the set $J$ of names above $a$. The first total for $a$ against rivals $S$ is the sum over $J\subseteq S^c$, with complements taken among all rivals. By subset inversion we can prescribe these deviations freely, setting the empty-set total to zero. Set the deviation to $-2$ on one four-set and $+1$ on every other nontrivial restriction containing $a$. Redistribute mass among global $a$-first ballots to give the chosen four-set the transfer row $(-6,-6,10)$. This preserves all first totals for $a$ and is feasible since the row sums to $-2$. Now $R_a=1$. Candidate $a$ is the strict CW, so no other name can be an SCW. All tests persist on an open set of positive Gaussian probability.

\emph{(c)} Work on compact sets of scaled histograms away from test boundaries. If winner $a$ loses a pair, its victor can become CW by moving up on ballots already ranking it above $a$. Otherwise $a$ is CW. Choose $b\ne a$ on a failed set. For a triple or four-set retain four names containing it. Swapping prefixes $jb$ to $bj$ above $a$ for the two remaining rivals gives $b$ a Borda lead and pair victories over both. Changing $bac$ to $bca$ gives $c$ a victory over $a$. No CW remains. Only $a$ could exclude $b$, and the failed test persists since the relevant $a$-first ballots stay fixed.

On a failed larger set, redistribute firsts among rivals above $a$ until all exceed $a$. First-preserving swaps make $b$ beat all rivals except $a$ and make $c$ beat $a$. Now $a$ drops and $b$ wins. In both cases eliminate outsiders $d$ first via $db\to bd$ above $a$. These changes leave the intended restriction intact and ensure $b$ beats every outsider. All moves cost $O(\sqrt n)$ together. Strict slack permits rounding and avoiding decisive ties. The perturbation in \appref{D1} gives the same limit when destinations must lie in $D_n^*$.

Symmetry and disjointness of the protection events give the limit $1-m\pi_W$.
\end{proof}
The strict gain in part (b) follows analytically for every $m\ge4$. To measure its size in Table~\ref{tab:fields}, we integrate Gaussian orthants at $m=4$ and use paired simulations for $m\ge5$ (\appref{D2}).

\begin{table}[htbp]
\centering
\small
\begin{tabular}{@{}rrrrr@{}}
\toprule
$m$ & IRV & Alternative & Gain (pp) & SE (pp) \\
\midrule
3 & .168870 & .168835 & .00348 & ---\\
4 & .347333 & .344233 & .31003 & ---\\
\midrule
5 & .49963 & .49479 & .4842 & .0030\\
6 & .62037 & .61533 & .5036 & .0038\\
7 & .71459 & .71008 & .4509 & .0017\\
8 & .78511 & .78136 & .3744 & .0028\\
9 & .83930 & .83634 & .2959 & .0022\\
10 & .88045 & .87822 & .2231 & .0021\\
\bottomrule
\end{tabular}
\caption{Unrestricted IC limits for IRV and $F_{69}$ at three, $W$ thereafter. Rows 3 and 4 are rounded evaluations. Rows 5--10 estimate magnitudes using 24 paired batches of $65{,}536$ Gaussian draws. SE refers to the gain in percentage points. Theorem~\ref{thm:W-all-m} proves its sign for all $m\ge4$.}
\label{tab:fields}
\end{table}
\begin{proposition}[Exact sharpness of the transfer weight $\alpha = 1/2$]
\label{prop:sharp-half}
At $m=4$ the digraph is acyclic for $0\le\alpha\le1/2$, with the largest protected set at $1/2$ in this range. Every $\alpha>1/2$ admits a finite profile excluding all four candidates.
\end{proposition}

\begin{proof}[Proof sketch]
Decreasing $\alpha$ only removes arrows. For $\alpha>1/2$, give two names just below quota two transfer deficits each. The other two names exceed quota. \appref{D3} makes all eight triple tests strict. Last-position swaps impose a majority cycle while preserving transfers. Clear denominators and add a uniform background.
\end{proof}

\begin{proposition}[Failure of winner monotonicity for $W$ at $m = 4$]
\label{prop:W-nonmono}
At $m = 4$, the first-transfer rule $W$ violates winner monotonicity, even on strict, tie-free profiles.
\end{proposition}

\begin{proof}
Take one ballot each of $ABDC$, $ADCB$, $BADC$, $BDCA$, $CADB$, $DBCA$, $DCBA$. With exclusions $AD,BC,DC$, $B$ beats $A$ by $11$ to $10$ in Borda points. Raise $B$ on the first ballot to $BADC$. Now $A$ drops below quota, the exclusions are $BA,BC,DC$ and $D$ beats $B$ by $13$ to $12$.
\end{proof}

\section{Strategic abstention}\label{sec:abstention}
\subsection{How often can a group benefit by withdrawing?}

Let $\eta_f(n,B)$ be the probability that a nonempty group of at most $B$ voters can elect a winner they all strictly prefer by withholding their ballots. At least one ballot must remain. The withdrawing voters may have different rankings \citep{Mohsin2024}. We compare risks over profiles, without predicting actual turnout.

\begin{theorem}[Abstention risk, computer-assisted]
\label{thm:abstain}
Under IC with three candidates and fixed priority, for all sufficiently large $n$ and all $1\le B\le n$,
\[
 \eta_{69}(n,B)>\eta_{\IRV}(n,B).
\]
\end{theorem}
\begin{proof}[Proof sketch]
Let $a$ win and $b$ be the target. Only $bac,bca,cba$ voters can withdraw. For IRV, abstaining $cba$ voters can save $b$ from elimination when $b$ already beats $a$. For $F_{69}$ this type suffices on cycles. When $a$ is a CW, withdrawing $bac$ ballots can instead create a cycle that elects $b$. \appref{E} proves that mixtures cannot lower the generic limiting cost. The interval calculation in \appref{E2} integrates these costs and gives a gap above $0.0005\min(t,1)$ for $B/\sqrt n\to t\in(0,\infty]$. For $B=o(\sqrt n)$, counting lattice layers gives a gap above $0.03 B/\sqrt n$ eventually. A subsequence argument completes the proof.
\end{proof}

At $B/\sqrt n\to0.2$, abstention risk rises from $3.2565\%$ to $3.5429\%$ while reporting risk falls from $10.8648\%$ to $9.5639\%$.

IRV has unrestricted limiting no-show risk $5.5827\%$, matching the negative abstention column of \citet[Table~6]{LepelleyMerlin2001}. Here we sample the election \emph{before withdrawal}. In the negative participation experiment of \citet{McCuneWilson2025}, one samples the smaller election and asks if adding identical ballots can elect their last choice. Reversing a particular change relates the witnesses but need not preserve their probabilities. Under $F_{69}$ the cycle contribution falls to $3.6184\%$, but voters who rank the new winner first add $2.0888\%$, bringing the total to $5.7072\%$. The rules agree on $94.6564\%$ of sincere profiles in the limit, yet disagree on $22.3308\%$ of majority cycles.

The fixed priority in Theorem~\ref{thm:abstain} matters for small budgets. Under the strict tests for both elections defined in \appref{E3}, the comparison reverses for sufficiently large even $n$ at $B=2$ and $B=4$.

\subsection{From abstention to strategic reports}
Can the abstainers also win by changing their ballots? For IRV, reinstate the entire group with ballots ranking the new winner $b$ first. Positive involvement preserves the victory \citep[Prop.~7]{LepelleyMerlin2001}. Our rule gives a stronger guarantee.

\begin{theorem}[Sharp bound for every electorate]
\label{thm:half}
Fix priority. Let $h$ be nondecreasing with $h(0)=0$ and Lipschitz constant at most $1/2$. Under $F_h$, if $s$ voters can elect a winner $b$ they all strictly prefer by withdrawing, at most $\lceil s/2\rceil$ of those voters can elect $b$ by changing their ballots. The bound is attained for every $s$. It fails for IRV.
\end{theorem}
\begin{proof}[Proof sketch]
Let $a$ win and $b$ be the target. Recall $P=P_{ab}$ and $Q=P_{ac}$. Write $u,d$ for the numbers withdrawing $bac,cba$. If $P\ge0$, change $\lfloor Q\rfloor+1$ of the $u$ ballots to $bca$. Otherwise change $\min(d,\lceil s/2\rceil)$ of the $d$ ballots to $bca$. \appref{E4} proves feasibility and sharpness, including ties.
\end{proof}
For both rules the event that either strategy works at budget $B$ is exactly the reporting event. Even a group mixing the two actions can be replaced by a reporting coalition of at most the same size (\appref{E4}). The absence of an advantage from allowing manipulators to abstain under IRV also appears in \citet{VolzRothe2026}. The half-budget guarantee concerns a group that succeeds by withdrawal alone. The no-show risk measures how often abstention alone suffices. Adding the risks would double count those profiles.

\section{Discussion}\label{sec:discussion}
\paragraph{Two objectives.}
For both IRV and $F_{69}$ every profitable withdrawal implies a profitable report at the same budget. Yet $F_{69}$ lowers reporting risk and raises abstention risk. New opportunities to elect a favorite outweigh the reduction in withdrawals to defeat a last choice. Can another rule improve both risks at every budget? Which pairs of risks lie on the Pareto frontier even within the two-slope family? We make no optimality claim for $F_{69}$.

\paragraph{Open comparisons.}
For $m\ge4$, comparing $W$ and IRV at $B/\sqrt n\to t\in(0,\infty)$ requires controlling the cost of attacks on unprotected profiles. It remains open whether a winner-monotone Condorcet extension beats IRV at every budget for these fields. For three candidates we have no effective bound on when the uniform comparisons begin to hold.

\paragraph{Reproducibility.}
The file \texttt{anc/README.md} gives the verification commands. Theorems~\ref{thm:uniform-dom} and~\ref{thm:abstain} use interval bounds. The sharp conversion bound in Theorem~\ref{thm:half} has an analytic proof.

\paragraph{Use of AI.}
OpenAI Codex assisted with developing and checking the proofs, finding examples and parameters, programming the certificates and simulations, and drafting and editing this preprint. AI-assisted reviews informed revisions.

\clearpage
\appendix
\renewcommand{\thesubsection}{\thesection\arabic{subsection}}
\begingroup
\fontsize{10.5pt}{13pt}\selectfont
\section{Why the decision has two slopes}\label{app:A}

For a strict victory let the score be $P-T(x,z)$ with $x=P-L$ and $z=P-F$. Assume $T$ is common across ordered pairs, lies between its two arguments and is homogeneous under positive rational scaling. Suppose every strict cycle has a marked source. A positive score marks an edge and zeros use one common priority. If $T(1,0),T(0,1)>0$, then on rational arguments there is a unique $0<e<1$, $0\le\mu\le1$ such that
\[
 [T(x,z)]_+=[z+h(x)-h(z)]_+,\qquad h(v)=\mu\min(v,0)+e\max(v,0).
\]
Only the positive part affects the decision since $P>0$.

\sub{Triangle constraints}
Let $x,y,z$ be centered counts of $abc,bca,cab$. Any positive rational cycle half-margins $p,q,r$ with sum $s=x+y+z>0$ can be realized up to common scaling. Take centered first totals $p-z,q-x,r-y$, recover the other cells by subtraction, clear denominators and add a large uniform background. For $u=T(x,z),v=T(y,x),w=T(z,y)$, necessarily $u_++v_++w_+\ge s$. Otherwise allocate strictly above all positive parts. All edges would be marked. With all thresholds positive equality is necessary since a strict excess permits allocating strictly below all three. Both allocations may be rational by density. Thus if $v,w>0$ then $u_+=[s-v-w]_+$.

For positive inputs $K(x,z)=T(x,z)-z$ sums to zero on triangles. Repeated vertices give antisymmetry, so $K=H(x)-H(z)$ with $H(x)=K(x,1)$. Homogeneity gives $H(ax)=aH(x)+H(a)$. Exchange $a,x$ and use $a=2$ to get $H(x)=e(x-1)$. Set $y=0$ with $x,z>0$. Positivity on both axes forces equality in the triangle sum, giving $T(1,0)=e$ and $T(0,1)=1-e$.

\sub{Mixed signs}
For $x<0$ the zero-input triangle gives $T(x,v)_+\ge x+(1-e)v$ and $T(w,x)_+\ge x+ew$ for large $v,w>0$. In triangle $(x,w,v)$ all three are then positive, so
\[
 T(x,v)-(1-e)v=x+ew-T(w,x)=h(x).
\]
Independently varying $v,w$ gives a function of $x$ alone, homogeneous and hence $\mu x$ for $x<0$. In any triangle with fixed $x,z$ take $y$ large and apply the identity for $u_+$. This proves the formula. Testing $(x,0),(0,x)$ for $x<0$ gives $0\le\mu\le1$. Large anchors recover $\mu$ uniquely. Conversely the scores sum to zero and priorities handle simultaneous zeros. Zero axis values require separate treatment.

\section{Finite profiles, ties and parameter choice}\label{app:B}
\sub{Completing the tie branch of Theorem~\ref{thm:exact-cost}}
Use $abc,acb,bac,bca,cab,cba$ in order. When $P=0$ and $Q\ge0$, cells 1, 2 and 5 cannot lose voters in an attack for $b$. If $P'>0$, electing $b$ requires $Q'<0$ and $M'>0$. Redirect all net increases of protected cells to cell 4. This cannot increase $Q'$ or decrease $M'$, and restores the tie. Candidate $b$ is then uniquely undefeated. Hence an optimum preserving $P'=0$ exists whenever any successful attack exists.

With protected cells fixed, write $y=\Delta N_3$ and $z=\Delta N_6$. Then $\Delta N_4=-y-z$. Total deficits equal $\max(|y|,|z|,|y+z|)$. At budget $B$ start with
\[
 \max(-B,-N_3)\le y\le B,\quad \max(-B,-N_6)\le z\le B,\quad
             -B\le y+z\le\min(B,N_4).
\]
We have $Q'=Q+y$, $M'=M-z$, and the first totals change by $0,-z,z$. Split into the nine sign combinations of $Q',M'$. Require $M'\ge0$. Rival $a$ remains undefeated exactly when $Q'\ge0$, and $c$ exactly when $M'=0$ and $Q'\le0$. Against each undefeated rival require $F_b-z$ to exceed the respective $F_a$ or $F_c+z$, allowing equality if $b$ has priority. All conditions reduce to integer intervals with the appropriate rounding. If $I_y,I_z,I_s$ are the intervals, feasibility means all are nonempty and $(I_y+I_z)\cap I_s\ne\varnothing$. This is a constant-size test. Binary search over caps costs $O(\log n)$.

\sub{Searching the cycle costs in Theorem~\ref{thm:exact-cost}(c)}
Count evaluations of $h$ and arithmetic operations at unit cost. Put $V=\min(N_5,\lceil P\rceil-1)$. Both $G_4$ and $K_5$ are nondecreasing. Scan $u=0,\ldots,d-1$, skipping values where $g-G_4(u)$ passes. Keep the least $v\in[0,V]$ making $k+G_4(u)+K_5(v)$ pass. Start at $V$, waiting until it works, then decrease $v$ while its predecessor works. The pointer never increases. Minimize $u+v$ against the fallback $d$ in $O(n)$ operations.

For any two slopes in $[0,1]$, first find by binary search the least $u_0<d$ making $g-G_4(u)$ fail. If none exists return $d$. At cost $s<d$ maximize $G_4(u)+K_5(s-u)$ over integers in $[\max(u_0,s-V),s]$. An empty interval fails. Check its endpoints and feasible integers next to $x_4$ and $s-x_5$, the only possible kinks. Feasibility persists upon increasing $u$ by one while $s+1<d\le N_4$. Binary search on $s$ therefore gives $O(\log n)$ total operations.

\sub{Coefficient choice}
The scores at $(0,0)$ reduce to $F_i$, recovering the three-name SCW immunity event. The rational pair $(27,1)/69$ has unrestricted risk $0.1688351035218850$. For comparison, the numerical pair $(0.3904673559,0.0144336146)$ gives $0.1688351028177635$ by the same independent orthant test. The difference is below $7.1\cdot10^{-10}$. Neither calculation proves global optimality.

\sub{Finite examples in Section~\ref{sec:asymptotics}}
For each histogram of size $n=48,49$, weight the indicator of successful manipulation by $n!/(6^n\prod_i N_i!)$. For each ordered pair of winners, \texttt{code/finite.cpp} searches backwards from all profiles electing the target, with fixed priority. An edge restores one sincere ballot preferring the target. Shortest path length equals coalition cost, since net deficits are willing and matching them directly to surpluses never costs more than the path. The rows labeled \texttt{IRV} and \texttt{Mono69} in \texttt{results/finite.csv} give the exact numerators with denominator $6^n$.

\section{Three-candidate reporting probabilities}\label{app:C}
\subsection{From finite attacks to Gaussian sections}\label{app:C1}
\sub{Positive scaled budgets in Theorem~\ref{thm:uniform-dom}}
On compact sets of centered, scaled counts all six ranking types have supply $n/6+O(\sqrt n)$. The explicit strict-cycle attack costs at most $\lceil M\rceil$ in unscaled votes. In the transitive case, after the two required transfers, additional transfers increase the decisive score at rate at least $1/2$ for $F_{69}$. Thus each finite limiting attack uses $O(\sqrt n)$ votes. Replacing strict inequalities by weak ones and rounding changes costs by $O(1)$ votes away from sincere decision ties. A passing outgoing score of a strict CW rules out that target at any budget by reachability. The finite costs are piecewise linear in the Gaussian limit, with no atoms at positive finite levels. The CLT gives the claimed CDFs. For diverging scaled budgets the same compact-set argument exhausts finite costs.

For IRV with $c$ eliminated and $a$ winning, the final $a,b$ tally cannot turn in favor of $b$ by willing reports. To eliminate $a$, both rivals must reach its first total. If $F_a<0$, moving $bca$ to $cba$ by $F_a-F_c$ plus slack works because $F_b+F_c=-F_a>2F_a$. If $F_a>0$, eliminating $a$ is impossible. To eliminate $b$ requires at least $(F_b-F_c)/2$ changes, attained by the same move when $F_a>0$. This benefits $c$ only when $Q<0$. When $F_a<0$, that cost is higher than dropping $a$.

\sub{Exact cone construction}
Use coordinates $F_a,F_b-F_c,(X_1-X_2)/2,(X_3-X_4)/2,(X_5-X_6)/2$. The IC precision matrix is diagonal with entries $9/2,3/2,12,12,12$. The code scales ballot forms by four and costs by $4\operatorname{lcm}(2,42,68)=5712$. Start from the order $P,M,Q>0$ for a transitive profile or $P,M,-Q>0$ for a cycle. Add signs of $F_a,F_b$ to give pointed cones. In a cycle retain the part with $a$ the marked source. Six labelings exhaust generic outcomes in either case.

Split whenever a sign, inverse branch, maximum or minimum needed by the paper's cost expressions varies over the rays. Keep both halves. New rays arise on edges crossing the splitting plane, where common active tests have rank three in dimension five. The final inequalities are checked again by enumerating independent sets of four binding tests and retaining feasible rays. For IRV the two cases split into four and two pointed cones. In total there are 46 transitive, 35 cyclic and six IRV cones before multiplying by six. See \texttt{code/exact/geometry.py}.

\sub{Checking the partition independently of integration}
The file \texttt{partition.py} reads the proposed half-spaces and cost normals. It works in six centered ballot coordinates of sum zero and introduces a free real budget $t>0$. It recomputes the pairs, first and last totals, and scores from the six rankings. For instance, in the transitive region a challenge by $b$ with cost below $t$ requires a failing $S_{ab}$, $t>Q$ and a positive outgoing score after moving mass $Q$ from $bac$ to $bca$ and $t-Q$ from $cba$ to $bca$. This uses the increasing score in Theorem~\ref{thm:exact-cost}, without using the inverse in the integration code. The analogous tests for withdrawals evaluate the score at the smaller of the budget and the deadline in \partref{E1}.

For each of the four risk calculations, let $E(t)$ be the resulting strict event for a representative labeling. If $C_j$ and $k_j$ are the proposed closed cones and linear costs, the program checks by exact linear real arithmetic that the interiors are disjoint and
\[
 \bigcup_j\bigl(\mathrm{int}(C_j)\cap\{k_j<t\}\bigr)
 \ \subseteq\ E(t)\ \subseteq\
 \bigcup_j\bigl(C_j\cap\{k_j\le t\}\bigr).
\]
Here the first union uses open cone interiors in the zero-sum space. The differences allowed by the two inclusions lie on finitely many null hyperplanes for each fixed $t>0$. The same test without the cost comparison checks the disagreement regions. The 87 reporting, 80 abstention and 8 disagreement cones pass. The test verifies the reduction from ballot formulas to regions. The derivation of the formulas and the subsequent numerical integration are separate steps.

\sub{The zero-slope column in Table~\ref{tab:f69-vs-irv}}
With $h=0$ the finite transitive cost in the limit is
$\min\{\max(Q,F_a-X_4),\max(P+M,F_a-X_6)\}$ when $F_a<0$ and infinite otherwise. For the cycle with $a$ winning, $F_a>0>F_c$ and the cost is $\min(M,-F_c)$ since $X_4+Q=-F_c$. The option \texttt{--zero} in \texttt{partition.py} verifies these formulas against ballot changes and checks six transitive and four cyclic cones. The cost scale is $8$ (four times the denominator multiplier $2$ printed by the program). The same integer recursion (\texttt{code/exact/integer.py --zero}) uses 472 intervals to $2^{22}$, with 48 terms and largest disk bound 1,692. All nonzero standardized cutoffs exceed 22. An independent reconstruction of the faces (\texttt{face\_audit.py --zero}) gives the same rounded entries on 198 intervals. In particular $U_0(1)-R(1)>2\cdot10^{-6}$. Equality at infinity follows analytically from~\eqref{eq:unrestricted-immunity}.

The zero-slope formulas can also be checked without the face recursion. Condition on $A=F_a,B=F_b,C=-A-B$. The three within-first-place contrasts $(X_1-X_2)/2,(X_3-X_4)/2,(X_5-X_6)/2$ are independent of each other and of these totals. Each has variance $1/12$. Thus $P,Q,M$ are conditionally independent normals with respective means $(A-B)/2,(A-C)/2,(B-C)/2$ and variance $1/12$. In the transitive region with $A<0$ the costs are $Q+(-B)_+$ and $P+\max(M,-C)$. For the union, first count $0<Q\le t+\min(B,0)$, then on its complement count $0<P\le t+\min(C,0)$ and $0<M\le t-P$, always requiring $P,Q,M>0$. In the cyclic region above, test $M\le t$ or $-C\le t$. These give a separate conditional integration of the column, with a factor of six in each region.

\subsection{A uniform certificate between budget values}\label{app:C2}
\sub{Recursion and limits}
Whiten the Gaussian. Within the span of a face write the actual cost as $\ell^\top Z$ and $p(t)$ the conditional probability of its constraints given $\ell^\top Z=t$. Write each facet normal $e=\alpha\ell+e_0$ with $e_0\perp\ell$. The residual test is $e_0^\top Z\ge-\alpha t$. Moving one boundary at a time gives
\[
 p'(t)=\sum_{e}\beta_e\phi(\beta_e t)p_e(t),\qquad
 \beta_e=\alpha/\|e_0\|.
\]
Here $p_e$ conditions further on equality and uses the same construction in the facet span. At $t>0$ the slice of a face on which cost is nonzero is a scaled copy of its unit-cost slice. Two distinct facets of this slice either do not meet or meet in codimension at least two, so simultaneous crossings contribute no first-order term. Omit stationary derivatives and faces on which cost vanishes identically. The root density is $p(t)\phi(t/\|\ell\|)/\|\ell\|$ per labeled cone. The verifier uses cost in units of $4\cdot1428$ on its coordinate space, so it multiplies the unscaled speeds by $4\cdot1428$. Each representative root has six labelings. The slice formula follows by conditioning an isotropic Gaussian first on cost and then on the boundary equation. On that facet this is the isotropic law in the facet span conditioned on the restricted cost. At infinity an adverse moving constraint gives zero. Otherwise at most two stationary tests remain, giving $1,1/2$ or $1/4+\arcsin(\rho)/(2\pi)$.

\sub{Analytic remainder and integer errors}
Integrate the face system backwards from $2^{31}$, then integrate root densities forwards. All nonzero speeds times this cutoff exceed 22 in absolute value. Even $6\cdot10^4$ standard Gaussian tails beyond 22 sum to less than $2^{-160}$, covering each node or root including labelings. On a slab $[l,r]$ put $t=r-hx$, $h=r-l$. On $|x|\le4$ the scaled kernel $h|\beta|\phi(\beta t)$ has modulus below $1/8$. On the first slab $r|\beta|<1/16$. Else $h\le r/10$ gives $\Re(t^2)\ge r^2/5$, so use $v e^{-v^2/10}/(10\sqrt{2\pi})$, $v=r|\beta|$.

Integrating along radii gives a valid disk bound $M=2+\lfloor\sum M_{\rm child}/2\rfloor$ starting from values at most one. For a root density use six times the sum of child bounds. The largest is 21,552. Cauchy's bound for 48 coefficients on $[0,1]$ is $2M/4^{48}$. The sum of absolute values of the true coefficients is at most $M\sum_{i\ge0}4^{-i}=4M/3$. The implementation tracks integer errors at scale $S=2^{160}$, with elementary kernels at $S^2$. Machin's formula and alternating arctangent series bound $\pi$. Exponentials use reduction by 4096, 75 terms and 12 outward squarings. For $v=r|\beta|\ge40$ the disk estimate bounds the coefficient sum by $2\cdot10^{-68}$. Otherwise the coefficients follow from $K'=\beta^2 h(r-hx)K$.

For a product, subtract the true product by first changing the child polynomial and then changing the kernel. The stored kernel coefficient norm times the propagated child error plus the kernel error times $2M_{\rm child}$ bounds the sum of absolute coefficient errors through the retained degree. Add division floors and the analytic tail. Signed integer packing uses 392-bit slots, with a bound checked before convolution.

\sub{A second arithmetic implementation}
The separate file \texttt{code/arbcheck.py} uses the same exact incidence data with Arb series at 184 bits, 42 terms, 12 subdivisions per octave and a cutoff of $2^{20}$. It uses 533 intervals, of which 305 lie in $[0,2]$. The slowest nonzero boundary has standardized distance above 30 at the cutoff. Fewer than $10^4$ Gaussian tails there contribute less than $2^{-195}$. The same disk argument gives remainder $2M/4^{42}$. Arb encloses every series coefficient directly. The analytic remainder is charged on evaluating the left endpoint of each face and on bounding each root density. This verifies the same barrier with a different mesh and arithmetic.

\sub{A check of the face construction}
The file \texttt{face\_audit.py} starts from the proposed inequalities and linear costs checked in \partref{C1}. It reconstructs rays by exact nullspaces and builds faces separately for each cone. If $U$ maps a face basis into the six centered ballot coordinates, its Gaussian precision is $6U^\top U$. Inverting this matrix gives the conditional variances and the signed speeds without using the first program's orthogonalization. Recursive comparison checks the terminal laws, signs, squared speeds and multiplicities, including the roots.

This check also repeats the integrations for reporting and abstention with 40 terms, 196-bit ball arithmetic and successive mesh ratios at most $11/10$ after the first interval. The cutoffs are $2^{19}$ and $2^{21}$, respectively. Every moving boundary is then more than 40 standard deviations away. To bound a polynomial on $[0,1]$ one can take the least partial sum of its coefficients. Indeed, the polynomial is a convex combination of these sums with weights $1-x,x-x^2,\ldots,x^{N-1}$. Subtracting the remainder gives an alternative lower bound for the affine comparison in \partref{C3}.

\subsection{Closing the three regimes}\label{app:C3}
\sub{All positive scales}
The primary mesh contains zero, $2^{31}$, $1/60$, $1/5$ and $k2^j/10$ for $10\le k\le19$, $-34\le j\le30$. On each of its 652 intervals bound the scaled difference of densities from below by its constant coefficient plus all negative higher coefficients, minus the two errors. Add $(t-l)/h$ times this bound to the cumulative lower gap at $l$. Comparing the two ends against $10^{-6}\min(60t,1)$ suffices by affinity since $1/60$ is a mesh point. Equality is allowed at zero alone. Beyond 2 use $R(2)-U_{69}(\infty)>10^{-6}$. The exact output \texttt{results/cost69.txt} is in units of $10^{-23}$. The optional \texttt{--plot} switch prints the same enclosures at the 342 positive mesh nodes through 1 used in Figure~\ref{fig:gain}. The abstention curve uses 202 nodes from the computation in \partref{E2}.

To bound the size of the gain, \texttt{--band} adds $j/200$ for $30\le j\le50$. Each slab in that range also has an upper bound from the constant and all positive higher coefficients plus both errors. Bounding the cumulative gap at the left endpoint and both extrema of the integrated affine bounds gives $0.0124<R(t)-U_{69}(t)<0.0131$ throughout (\texttt{results/band.txt}).

Independently, in the unrestricted calculation use $X_5>\psi(X_1)$, $X_3>\psi(X_2)$ from Theorem~\ref{thm:uniform-dom}. Split the plane at $X_i=0$, $F_a=0$ and the lines $u X_i+(v-1)F_a=0$ for $i=1,2$, $u\in\{\mu,e\}$ and $v\in\{0,\mu,e\}$. On each of the 30 sectors the two bounds are linear. For each four-dimensional orthant interpolate all correlations incident to one coordinate from zero to their final values. Plackett's derivative for each changed correlation is the corresponding bivariate density at zero times the conditional bivariate orthant probability. The latter uses the arcsine formula. Validated ball integration in \texttt{finite/code/orthants.py} gives the unrestricted gap in $(0.0000348105010704479825,0.0000348105010704479826)$.

\sub{Small integer budgets}
On the zero-sum histogram space the six kink, 24 score, three pair and three first-count walls have distinct normals up to scale, checked in \texttt{code/walls.py}. Two simultaneous strips of width $O(B+1)$ have mass $O((B+1)^2/n)$ by fixing three free coordinates, using an invertible minor on the other two and summing the Stirling Gaussian bound. At a lone pair tie the third name may beat both. If both beat the third, plurality chooses one adjacent outcome. Otherwise the tied name beating the third wins on the adjacent CW side. Score priority and IRV also select an adjacent outcome on an isolated tie. A kink alone cannot switch the winner.

For IRV use its three first-count differences and three pair comparisons. Include the first differences also to isolate priority among undefeated names for $F_{69}$. Each profitable one-vote direction $d=e_j-e_i$ maximizing normal advance is a member of the integer basis $\{e_k-e_i:k\ne i\}$ of the zero-sum lattice. Every line parallel to $d$ meeting a regular wall patch has unit lattice spacing in this basis. The outcome on the wall belongs to one side, so precisely $B$ consecutive starting points cross in at most $B$ steps regardless of the lattice offset. No combination can gain more normal distance. On central compacts there are enough type-$i$ voters to repeat the move. The four-dimensional transverse Riemann sum gives the Gaussian strip coefficient. In these coordinates the lattice has unit covolume, so there is no additional spacing factor. Truncate scaled histograms to compact sets and then remove the truncation using the Gaussian Stirling envelope. Consequently for $1\le B=o(\sqrt n)$ the leading coefficient of $B/\sqrt n$ equals the Gaussian right derivative. The difference exceeds $0.1699$. Along any sequence of budgets take a convergent subsequence of $B/\sqrt n$ in $[0,\infty]$. The three bounds give Theorem~\ref{thm:uniform-dom} including its normalized liminf.

\section{The first-transfer rule and larger fields}\label{app:D}
\subsection{Why the protection event is exact}\label{app:D1}
Fix $m\ge4$. Work first on a compact set of scaled counts off the finitely many boundary hyperplanes. Every ranking has linear supply. Any finite list of changes of size $O(\sqrt n)$ with strict scaled slack can be implemented with integer rounding. If a name $a$ is protected it is the sincere strict CW. A voter preferring $b$ cannot remove a first place for $a$ on a restriction containing both. When an $a$-first ballot on a four-set changes its second name, its true ranking would have $a$ above $b$, which is impossible for a changer. Thus $F_a$ and each $2F_a-D^*_{aj}$ cannot decrease. While the pair remains $a$ stays safe above four and excludes $b$ at four if there is no undefeated finalist. If someone is undefeated it cannot be $b$.

\sub{Attacks when protection fails}
Conversely let $a$ be the winner. If $b$ beats $a$, promote $b$ past each other rival $j$ by swapping $jb$ to $bj$ above $a$ until $b$ is CW. Suppose now $a$ is CW. For a failed restriction select any other name $b$ in it. Use only rankings with $b$ above $a$, maintaining that comparison.

For a failed triple or four-set retain a four-set containing it. Swap prefixes $jb$ to $bj$ with both above $a$, for the other two rivals $j$. Give $b$ victories over both and a sufficiently large Borda lead. Swap $bac$ to $bca$ for one such rival $c$ to defeat $a$, budgeting the Borda lead to survive that change. On the failed restriction the entire list of $a$-first ballots is unchanged, since $b$ is present and above $a$. No one is undefeated and only $a$ could exclude $b$, which the failed test prevents.

For a failed restriction of at least five names, redistribute the other first counts until all exceed $a$'s. This is possible since $a$ is below quota. Work on ballots placing $a$ last on that restriction. Then swap $ejb$ to $ebj$ above $a$ with a third rival $e$ to make $b$ beat each $j$. Swap $bac$ to $bca$ to defeat $a$. These swaps preserve first counts. Thus $a$ drops first on that restriction and $b$ becomes CW.

In either construction eliminate outsiders $d$ first by swapping $db$ to $bd$ above $a$. These swaps disappear on the retained set. Use enough of each prefix to put every outsider below every retained first count on every intermediate restriction containing it, and to give $b$ all outsider victories. No outsider can win early and there is no retained CW until intended. To avoid unused ties, fix a ranking with $b$ above $a$ in linear supply. Transfer small positive masses from that ranking to every other ranking. These directions span the zero-sum space, so a generic point in the open box of admissible transfers avoids all the tie hyperplanes. The strict attack conditions persist. Removing the compact truncation proves $\rho_W\to1-m\pi_W$ by disjointness and symmetry.

\sub{The IRV benchmark at diverging scaled budgets}
For completeness, we show why the unrestricted IRV limit of \citet{DePanafieuDurandPerarnau2026} also holds when $B_n/\sqrt n\to\infty$. An SCW is immune. Otherwise let $a$ be the sincere IRV winner and take a restriction $R$ containing $a$ on which its first count is strictly below quota. We work on the same compact sets as above. If $|R|=2$, its other name $b$ already beats $a$. For $|R|\ge3$ redistribute firsts on $R$ among the rivals of $a$ until all exceed $a$. The average of their counts exceeds $a$'s, and swaps on rankings placing $a$ last on $R$ realize any required redistribution of this size. All such voters prefer every rival in $R$ to $a$.

After $a$ drops, choose $b$ with the most first places on $R\setminus\{a\}$, perturbing the redistribution slightly to break any tie. For each proper subset of this latter set containing $b$ and a rival $c$, take a name $j$ omitted from the subset but in $R\setminus\{a\}$. Swap prefixes $jcb$ to $jbc$ above $a$. These swaps preserve the first counts before and immediately after dropping $a$, and on smaller restrictions can only transfer firsts to $b$. Use enough to put $b$ strictly ahead on each such subset. Finally eliminate all outsiders before reaching $R$ by the $db\to bd$ swaps above. These leave every restriction inside $R$ unchanged. Thus $b$ survives to win. The total cost is $O(\sqrt n)$ because there are finitely many restrictions and all initial count differences have that order. The argument uses only willing voters, and rounding with slack is possible. This gives the required limit.

\subsection{Evaluating the probabilities in Table~\ref{tab:fields}}\label{app:D2}

\sub{Four names}
The SCW probability is four times a seven-test Gaussian orthant. The extra probability is twelve times a nine-test orthant consisting of three pair tests, three triple tests, $-F_a>0$ and $2F_a-D^*_{aj}>0$ for two specified rivals. The three choices of pair are disjoint because $\sum_jD^*_{aj}=F_a<0$ precludes all three inequalities. Summing centered ballot products gives rational covariance $G$ up to positive rescaling. The SCW probability and additional probability of protection round to $0.652666962512459$ and $0.003100292849072$, respectively.

Here is the orthant computation in \texttt{code/moments.py}. After positive diagonal rescaling set $H=(\|G\|_\infty+1)G^{-1}-I$ and $A=I+sH$, $0\le s\le1$. For each principal restriction let $Z$ be the integral of $\exp(-x^\top Ax/2)$ on its positive orthant and $Y$ its vector of first moments. A subscript $-i$ denotes a deleted coordinate. Integration by parts gives $Y=A^{-1}(Z_{-i})_i$ and
\[
 (\sqrt{\det A}\, Z)'=\sum_{i<j}\frac{\operatorname{adj}(A)_{ij}}{2s\sqrt{\det A}}
       \left(Y_{-i,j}+Y_{-j,i}\right).
\]
Indeed, integrating $\partial_i(x_j e^{-x^\top Ax/2})$ expresses $A$ times the second-moment matrix as $ZI$ plus the off-diagonal face moments. Substitute $H=(A-I)/s$ in the derivative. The apparent pole is removable.

Starting at $Z=(\pi/2)^{k/2}$ in dimension $k$, use steps at most $(s+1/\|H\|_\infty)/5$. On the complex disk of radius four step units the real precision dominates $A(s)/5$. The Taylor tail at one step is bounded by $2\cdot3^k/(4^N\sqrt{\det A(s)})$. Use 48 and 64 terms with 256-bit balls. Multiply the terminal integral by $\sqrt{\det A(1)}/(2\pi)^{k/2}$. A separate check in \texttt{four\_audit.py} reconstructs both events from rankings and interpolates the covariance from the identity using Plackett's formula \citep{Plackett1954}. The two enclosures agree to the precision reported in Table~\ref{tab:fields}.

\sub{Five through ten names}
Generate independent centered normals $Z_J$ of variance $1/[m\binom{m-1}{|J|}]$, indexed by the sets above $a$. The scaled centered first total on rival set $S$ is
\[
 T_S=\sum_{J\cap S=\varnothing}Z_J-\frac{\sum_J Z_J}{|S|+1}.
\]
The code uses a subset sum transform. For $|S|=3$ let $U_{Si}=D^*_{ai}-T_S/3$ on the corresponding restriction. Conditional symmetry within each set $J$ makes these residuals independent of the $Z_J$ in the Gaussian model. For triples $S,T$, union $L$, $i\in S,j\in T$ the covariance of $U_{Si},U_{Tj}$ is $(p-1/9)/(|L|+1)$, where $p$ is the probability that $i,j$ come first within $S,T$ respectively. Conditioning on the first name in $L$ gives
\[
 p=\begin{cases}1/|L|&i=j,\\
 (\ind_{i\notin T}+\ind_{j\notin S})/(3|L|)& i\ne j .
 \end{cases}
\]
Activity is equivalent to $T_S>\min(0,3\med_i U_{Si}/5)$. Solve all tests for the common $Z_\varnothing$ and integrate its tail analytically. The same draws underlie both estimates. The output uses 24 independent batches of $2^{16}$ draws and reports the standard deviation of paired batch gains divided by $\sqrt{24}$. The code is in \texttt{code/fields.py}.

\subsection{Why every larger weight can exclude everyone}\label{app:D3}
\sub{Proof of Proposition~\ref{prop:sharp-half}}
At $\alpha=1/2$ the exclusion graph is acyclic by Theorem~\ref{thm:W-all-m}. At any smaller nonnegative weight, $R_i(\alpha)\le R_i(1/2)$ for every candidate. Every edge present at the smaller weight is therefore present at the endpoint. The same implication for protection on all four-name restrictions proves the inclusion claim.

\sub{A four-cycle above the endpoint}
It suffices to treat rational $\alpha \in (1/2, 1]$ (since $R_i(\alpha)$ is nondecreasing in $\alpha$). Set $c = 1/\alpha \in [1, 2)$ and $\delta = (2 - c)/4 > 0$, so $c + 2\delta < 2$. Define centered first-place deviations
\[
  (F_0, F_1, F_2, F_3) = (-1,\, -1,\, c + 2\delta,\, 2 - c - 2\delta),
\]
where $F_2,F_3>0$. Write $u=c+\delta$, $v=2u-1$. The centered rows, omitting the diagonal and in increasing column order, are
\[
 \begin{array}{ll}
 (v,-u,-u),&(-u,-u,v),\\
 (2,F_2-2,0),&(2,2,F_3-4).
 \end{array}
\]
Every row sums to $F_i$. Rows 0 and 1 have activity $\alpha\delta>0$. For $0\to1\to2\to3\to0$, the two triple slacks per edge are $(1,1),(v-1,1),(\delta,\delta),(F_3+v,F_3)$, all positive.
Split each $D^*_{ij}$ equally between the two rankings $(i, j, k, l)$ and $(i, j, l, k)$. Because transferring weight between $(k, l, r, s)$ and $(k, l, s, r)$ alters only the pairwise margin $P_{rs}$ while leaving every $F_i$ and every $D^*_{ij}$ invariant, we can independently set $P_{01}, P_{12}, P_{23}, P_{30} > 0$. Clearing denominators and adding a sufficiently large uniform integer $K$ to all $24$ rankings yields a valid finite strict-ranking profile with no undefeated candidate on which $0 \to 1 \to 2 \to 3 \to 0$ all fire (e.g., $n = 336$ at $\alpha = 1$, $n = 720$ at $\alpha = 2/3$, $n = 1104$ at $\alpha = 3/5$).

The construction uses rational parameters. For any real weight above $1/2$ choose a rational weight between $1/2$ and the smaller of that weight and one. All four exclusions persist when the weight increases.

\section{Strategic abstention and winner agreement}\label{app:E}
\subsection{When can a group improve by withdrawing?}\label{app:E1}
Write $x,y,z,w,v,r$ for the centered counts of $abc,acb,bac,bca,cab,cba$ in that order. Let $A=x+y$, $D=z+w$, $C=v+r$ and $P=A+v$, $Q=A+z$, $M=D+x$ be centered first counts and the half-margins of $ab,ac,bc$. We use real costs on generic profiles. With $a$ winning and $b$ desired, only $bac,bca,cba$ may withdraw. For respective masses $u,t,d$ of sum $s$, each cell gains $s/6$ before losing its deletions, so
\[
 P'=P+s/2,\qquad Q'=Q+s/2-u,\qquad M'=M-s/2+d.
\]
\sub{IRV}
No abstainer ranks $a$ first. Thus $a$ survives the first round after withdrawal, since the eliminated candidate originally had fewer first places than $a$ and cannot gain any. If $b$ originally lost the final to $a$, withdrawing voters who prefer $b$ could only increase that defeat. Hence $b$ must be eliminated first in the original election and $c$ after withdrawal. The initial tests are $D<\min(A,C)$ and $Q>0$. Saving $b$ and beating $a$ require $C-D<d-u-t$ and $s<-2P$. Pure $cba$ therefore suffices. The infimum is $C-D$ if $C-D<-2P$, infinite otherwise.

\sub{The rule $F_{69}$ when $P>0$}
Since $P'>0$, $b$ must win a cycle with $Q'<0<M'$ and $S'_{ab}<0<S'_{bc}$. But $S'_{ab}=A+s/3+h(v+s/6)-h(x+s/6)$ strictly increases. An initial cycle electing $a$ is impossible. Thus $a$ starts as CW. We need $u>Q+s/2$, hence $s>s_0=2Q$ and $M'<M-Q$. Evaluate $J=S'_{ab}$ and $K=S'_{bc}$ at $u=s_0$, $t=d=0$.
\[
 \text{Finite iff}\quad P,Q>0,\quad M>Q,\quad J<0<K.\qquad \text{Cost infimum }2Q.
\]
Indeed $S'_{bc}=D-2s/3+d+h(x+s/6)-h(w+s/6-t)$. With $\delta=s-s_0>0$, $t+d<\delta/2$ and $L=27/69$, its increase over $K$ is at most $-2\delta/3+d+L(\delta/6+t)<0$. Conversely a little more than $s_0$ pure $bac$ works. Only one rival can meet the margin test.

\sub{The rule $F_{69}$ when $P<0$}
Initially $Q>0>M$ and $S_{ac}>0>S_{ba}$. The opposite cycle is impossible since $Q'<0$ implies $u>s/2$ and $M'<0$. Thus $s<-2P$. At fixed $s$, pure $cba$ maximizes $M',Q'$ and raises $S'_{ba}$ over a mixed deletion by at least $(1-2L)(u+t)$ by Lipschitz continuity. It keeps $S'_{ac}=A+s/3+h(z+s/6)-h(y+s/6)>0$. By cyclic balance $S'_{ba}>0$ then suffices on a cycle. Put
\[
 T(s)=D+s/3+h(r-5s/6)-h(z+s/6),\quad m=\min(-2P,-2M).
\]
If $T(m)>0$, the infimum is its first zero before $m$. Else it is $-2M$ if $M>P$ (a new CW), infinite if $M<P$. Indeed, on each piece of $69T$ the slope is $(138-5p-q)/6$ where $p,q\in\{1,27\}$ are the respective slope numerators. The sole negative slope has $r'=r-5s/6,z'=z+s/6$ both negative. There $T=-P-s/2-[r'-h(r')]-h(z')>0$ for $s<-2P$. All zero crossings are upwards. Before the deadline a zero on piece $(p,q)$ has cost $-6(69D+pr-qz)/(138-5p-q)$.

On the CW branch $u>0$ is necessary, and a group consisting entirely of voters ranking $b$ first suffices. On the cycle branch $d>0$ is necessary. Indeed, for $d=0$, $M$ decreases and $S_{ba}$ falls by at least $(2/3-L)s$. A group consisting entirely of voters ranking $a$ last suffices. The two events are disjoint away from boundaries.
\subsection{Separating two sources of abstention risk}\label{app:E2}
For $B/\sqrt n\to t>0$, divide centered counts and costs by $\sqrt n$. The six counts converge to $(G-\bar G\mathbf 1)/\sqrt 6$ for independent standard normals $G_i$. Let $R$ be the IRV limit and $U_+,U_-$ the contributions to $F_{69}$ from an initial CW and cycle, respectively. Appendix~\partref{E1} gives single-type witnesses even though the event allows arbitrary mixtures. In percentages we obtain
\begin{center}\small
\begin{tabular}{@{}rrrrrr@{}}\toprule
$t$ & $R$ & $U_+$ & $U_-$ & $U_++U_-$ & Excess (pp)\\\midrule
0.05 & 1.0113 & 0.4339 & 0.7161 & 1.1500 & 0.1387\\
0.10 & 1.8857 & 0.7945 & 1.3152 & 2.1097 & 0.2239\\
0.20 & 3.2565 & 1.3281 & 2.2148 & 3.5429 & 0.2865\\
0.50 & 5.1666 & 1.9790 & 3.3779 & 5.3569 & 0.1904\\
1.00 & 5.5757 & 2.0876 & 3.6138 & 5.7013 & 0.1256\\
$\infty$ & 5.5827 & 2.0888 & 3.6184 & 5.7072 & 0.1245\\\bottomrule
\end{tabular}
\end{center}
\bl{For all $0<t\le\infty$, both $U_+(t)+U_-(t)-R(t)$ and $R(t)-U_-(t)$ exceed $0.0005\min(t,1)$. The latter comparison concerns the original-winner-last event.}

\sub{From strict inequalities to limiting probabilities}
Project each strict linear system for success onto the source coordinates. The resulting finite union of polyhedra has null boundary. A tied destination lies in the closure of strict successes. Perturb the source keeping deletions fixed. For IRV realize priority by separating tied firsts and favoring the final winner in a tied final (the eliminated ballots' lower ranks can vary independently). For $F_{69}$ add infinitesimal centered support ranking the new winner first. On a cycle $b>j>k>b$ use $bjk$, as in \partref{E4}. This breaks undefeated ties and improves the outgoing score while lowering the incoming score. Further generic perturbations avoid unused ties. At a binding cap decrease deletions slightly after making decisions strict. Conversely strict successes with slack permit rounding since each cell has $n/6+O_{\pr}(\sqrt n)$ ballots. At infinity project without the cap for an upper bound and let finite caps increase for a lower bound.

\sub{A closed-form check for IRV}
In the Gaussian scaling of \partref{E1}, put $T=-3D/\sqrt2$ and $V=\sqrt{3/2}(A-C)$. These are independent standard normals. The two first-count inequalities become $T>0$ and $|V|<\sqrt3\,T$. Given the first counts, the tests $Q>0$ and $2P<D-C$ are independent and have probabilities $\Phi(\sqrt2 V)$ and $\Phi(-\sqrt6 T)$, respectively, by the within-pair contrasts in \partref{C1}. Here $\Phi$ is the standard normal CDF. Symmetry in $V$ replaces the first probability by $1/2$. Including the six labelings gives
\[
 R(\infty)=3\int_0^\infty\phi(t)\bigl(2\Phi(\sqrt3\,t)-1\bigr)\Phi(-\sqrt6\,t)\,\dd t
 =\frac{3}{2\pi}\left(\frac{\pi}{3}-\arcsin\frac{3}{\sqrt{14}}\right).
\]
Indeed, with an independent standard normal $Z$, apply the trivariate orthant formula to $(T,\sqrt3 T-V,-\sqrt6 T-Z)$ and subtract the bivariate term for the first and third coordinates with the weights in the integrand. The trivariate formula follows by expanding the three positive-sign indicators. Odd sign products have zero mean and each pair contributes $2\arcsin(\rho)/\pi$ at correlation $\rho$.

\sub{Agreement}
Relabel so that IRV drops $b$ and elects $a$. Thus $D<A,C$ and $Q>0$. For $P>0$ both elect $a$. For $P<0<M$, IRV misses CW $b$ (mass $0.0338430194$). For $P,M<0$ the decision changes iff $S_{ac}<0$ or $S_{ba}>0$ (mass $0.0195929870$). Both masses include all six labelings. Dividing the second by the cycle probability $1/4-3\arcsin(1/3)/(2\pi)$ gives $22.3308\%$.

To compare with $F_0$, relabel each cycle as $a>c>b>a$ with $A>0>D$, so $F_0$ elects $a$. Integrating the same score test yields $99.6374\%$ agreement between $F_0$ and $F_{69}$ overall and $4.1323\%$ disagreement on cycles.

\sub{Numerical certificate}
Use \partref{C1}--\partref{C2} with cost scale $4\operatorname{lcm}(132,106,2)$. Split at signs required by \partref{E1}, including kinks before $m$. There are 2 IRV, 13 initial CW, 21 new CW and 44 score-crossing cones, plus 8 disagreement cones using dummy cost $A-D$. Each represents six labelings. The verifier \texttt{participation/code/evaluate.py} uses 164-bit Arb arithmetic, 36 terms and 442 intervals to $2^{20}$. All nonzero standardized distances there exceed 30. Charge $2^{-195}$ at each terminal value and $2M_{\rm disk}/4^{36}$ per series as in C2. Use the affine bounds of C3 on all 214 intervals through 2. Beyond 2 compare the larger risk at 2 with the smaller at infinity. A separate triangulation checks unrestricted totals and agreement on the same event geometry.
\subsection{How tie conventions change the leading term}\label{app:E3}
For $1\le B=o(\sqrt n)$ write the no-show risks as $c_f(n,B)/\sqrt n+o(B/\sqrt n)$. Use the same 36 distinct walls as in C3. Two strips contribute $O((B+1)^2/n)$. Away from their intersections the active decisions and signs on a wall patch stay fixed. For a normal of lattice spacing $h$ and maximal willing advance $w$ per ballot, each accessible source layer contributes $h/w$ times the corresponding continuous derivative to $c_f$. Indeed, complete the primitive normal to an integral basis on the fixed-$n$ lattice. Stirling's formula and the transverse Riemann sum of C3 give the same surface density on each layer at distance $O(B)=o(\sqrt n)$. Multiplying by width $w$ gives the continuous derivative, by spacing $h$ the per-layer coefficient. Appendix~\partref{E1} supplies the maximizing ballot.

\sub{First counts and margins}
We compare fixed priority with a strict version in which both the original and the reduced election must pass the rule's strict tests. IRV requires a unique candidate for elimination and a strict final when needed. For $F_{69}$ require nonzero pairwise margins and, on cycles, nonzero victory scores. The denominator in both versions includes every sincere IC profile.

For IRV, at an active elimination tie the fixed priority decides which side contains the tied layer. Thus $B$ layers of the first-count difference contribute, compared with $B-1$ under strict tests. Writing $I\approx0.216329178899$, we have $c_{\rm IRV}=BI$ or $(B-1)I$, respectively. A willing group cannot profit by crossing an isolated final tie.

For $F_{69}$ the two margin attacks cross $0\le 2Q<B$ and $-B\le2M<0$, respectively. At a tie the unique undefeated name wins. The two wall patches coincide after interchanging $a,b$ since one election is on the CW side and the other on the cycle side of the same boundary. At the common wall, one deleted ballot advances the full margin by one in either direction. The two one-sided Gaussian derivatives therefore coincide. Write $d_0\approx0.09462681410$ for their common value. Full margins have parity $n$ and spacing two. The complementary layer counts sum to $B$ with fixed priority. With strict tests both endpoints are excluded. The margin contribution is $H d_0$, where the factor of two per layer comes from the lattice spacing.
\[
 H_{\rm priority}=2B,\qquad H_{\rm strict}=4\,\#\{1\le j<B:j\equiv n\pmod 2\}.
\]
When two tied candidates both beat the outsider, willing deletions strengthen the old winner against the target, so this tie gives no extra attack.

\sub{Score crossings}
For $(p,q)=(1,1),(1,27),(27,1)$ the derivatives $d_{pq}$ are approximately $0.04390821192$, $0.01725421791$, $0.00001261752$ (all derivative errors, including those for $I$ and $d_0$, are below $10^{-8}$). Put $w_{pq}=(138-5p-q)/6$. The score $69S_{ba}=69D+pr-qz$ lies in $\mathbb Z-(138+p-q)n/6$ with unit spacing since $\gcd(69,69-q,p)=1$ and one coefficient is zero. Let $k_{pq}$ count layers in $[-Bw_{pq},0]$. With fixed priority give each endpoint half weight by symmetry over labelings. With strict tests omit both endpoints. Then
\[
 c_{69}=H d_0+\sum_{p,q} k_{pq}\,d_{pq}/w_{pq}.
\]
Adding six to $B$ increases $c_{69}-c_{\rm IRV}$ by $6(2d_0+\sum d_{pq}-I)>0.2045$. For $n\bmod6$ and $B=1,\ldots,6$, \texttt{participation/code/layers.py} gives a gap above $0.033B$ with fixed priority. Under strict tests only even $n$ with $B=2,4$ yield negative coefficients, both above $-0.097$. The six-step increment extends these conclusions to all $B$. Taking convergent subsequences of $B/\sqrt n$ and applying \partref{E2} proves Theorem~\ref{thm:abstain}.

\subsection{How many abstainers would need to change a ballot?}\label{app:E4}
Fix priority. Let $h$ be nondecreasing with $h(0)=0$ and Lipschitz constant $L\le 1/2$. Use the notation of \partref{E1}. The $s=u+t+d\ge1$ abstainers all prefer $b$ to $a$ and their withdrawal changes the winner from $a$ to $b$. Primes refer to abstention. Double primes refer to replacing selected sincere ballots by $bca$ in the original election. Put $k_0=\lceil s/2\rceil$.

\sub{Case 1. The original winner does not lose to the target}
If $P\ge0$, then $P'>0$. Thus $b$ must win a cycle, requiring $Q'<0<M'$, a failing $S'_{ab}$ and a passing $S'_{bc}$, with priority as in Section 5. Since $S'_{ab}-S_{ab}\ge s/3-Ls/6>0$, an original cycle electing $a$ is impossible. Thus $Q\ge0$. With $k=\lfloor Q\rfloor+1$, the strict inequality $u>Q+s/2$ gives $u\ge\lfloor s/2\rfloor+k$. Hence $1\le k\le k_0$. Also $d\le s-u<s/2$ gives $M>M^\prime>0$.

Switch $k$ of the abstaining $bac$ voters to $bca$. Then $Q''<0$, $M''=M>0$ and $P''=P$. If $P=0$ only $b$ is undefeated. Otherwise $S''_{ab}=S_{ab}$ fails. With $g=S_{bc}$,
\[
 S''_{bc}\ge g-Lk,\qquad S'_{bc}\le g-2s/3+d+L(s/6+t).
\]
Subtract and use $d=s-u-t$. The resulting lower bound is
\[
 S''_{bc}-S'_{bc}\ge (1-L)(s/6+k+t)-1/2>0.
\]
The last inequality uses $L\le1/2$, $s\ge1$ and $k\ge1$. Thus $b$ wins even if its abstention victory used priority.

\sub{Case 2. The target defeats the original winner}
For $P<0$ initially $Q>0>M$, $S_{ac}$ passes and $S_{ba}$ fails. Take $k=\min(d,k_0)$ voters of type $cba$. Switching them to $bca$ keeps $P,Q,S_{ac}$ fixed and gives $M''=M+k\ge M'$. If $M''\ge0$ only $b$ is undefeated. Else $M'<0$ so $b$ must win a cycle with $S'_{ba}$ passing. We have
\[
 S''_{ba}=D+k+h(r-k)-h(z),\quad
 S'_{ba}=D+d-2s/3+h(r+s/6-d)-h(z+s/6-u).
\]
If $k=d$, the two argument shifts have total absolute size $s/6+|s/6-u|\le s$, so the difference is at least $(2/3-L)s>0$. If $k<d$, replacing all withdrawals algebraically by $cba$ raises $S'_{ba}$ by at least $(1-2L)(s-d)\ge0$, even if the fictitious count goes negative. Hence $S'_{ba}\le T(s)$. Now $s\ge2$ and $s/3<k=k_0\le5s/6$. Thus $r-k\ge r-5s/6$ and $z\le z+s/6$. Monotonicity gives $S''_{ba}-T(s)\ge k-s/3>0$. In either case $S''_{ba}$ passes, so $k>0$. Together with $S_{ac}$ passing this elects $b$.

\sub{Sharpness and IRV}
For every $s\ge1$ take counts $(2s,0,5s,s,5s+1,0)$. Here $2(P,Q,M)=(s+1,s-1,3s-1)$ and $a$ wins. Remove $s$ ballots $bac$. Now $2Q'=-1$, $P',M'>0$, $S'_{ab}\le-s/2+1/6<0$ and $S'_{bc}\ge s-1/3>0$. To elect $b$ by willing reports one must make $Q$ negative since $P$ cannot fall. Since each report can lower $Q$ by at most one, this requires at least $\lfloor(s-1)/2\rfloor+1=\lceil s/2\rceil$ reports.

IRV elects $a$ on $8acb,7bac,14cba$. Withdrawing eight $cba$ elects $b$. The first counts change from $(8,7,14)$ to $(8,7,6)$. After at most four reports $c$ still has at least ten firsts out of 29, guaranteeing survival, while $b$ obtains at most eleven votes against $c$. Thus $b$ cannot win.

\sub{Allowing both actions in the same coalition}
Even allowing some to withdraw and others to report gives the reporting event at the same cap. Reinstate each abstainer with a ballot preserving the desired winner $b$. IRV allows any $b$-first ballot. For $F_h$, add a $b$-first vote if $b$ is undefeated, making $b$ CW. On a cycle $b>j>k>b$ add $bjk$. This preserves $j>k$, raises $S_{bj}$ by at least $2/3-L$ and lowers $S_{kb}$ by at least $1/3-L/6$. Hence $b$ remains elected, including when its defeat disappears. Omit unchanged ballots from the coalition.

\endgroup
\clearpage
\phantomsection
\addcontentsline{toc}{section}{References}
\fontsize{10.5pt}{12.7pt}\selectfont
\setlength{\bibsep}{3pt plus .5pt}
\bibliographystyle{plainnat}
\interlinepenalty=10000\relax
\bibliography{references}
\end{document}